\documentclass[journal]{IEEEtran}
\IEEEoverridecommandlockouts

\usepackage{amsmath,amssymb,amsthm,enumitem,mathtools,mathrsfs,bbm,cite,color,comment,graphicx,microtype,xcolor}
\usepackage[caption=false,font=footnotesize]{subfig}
\usepackage[nolist]{acronym}
\usepackage[USenglish]{babel}
\usepackage[T1]{fontenc}
\usepackage[utf8]{inputenc}
\usepackage{algpseudocode}
\usepackage{float}
\usepackage[ruled,vlined]{algorithm2e}
\usepackage[normalem]{ulem}

\usepackage[figurename=Fig., labelsep=period, font=small]{caption}

\usepackage{tikz,pgfplots}

\usepgfplotslibrary{groupplots}
\usetikzlibrary{calc}
\usetikzlibrary{arrows,shapes.geometric}
\pgfplotsset{compat=newest}
\pgfplotsset{
/pgfplots/ybar legend/.style={
/pgfplots/legend image code/.code={%
\draw[##1,/tikz/.cd,bar width=0.1cm,yshift=-0.2em,bar shift=0.5*\pgfplotbarwidth]
plot coordinates {(0.5*\pgfplotbarwidth,0.6em) (2.5*\pgfplotbarwidth,0.4em) (4.5*\pgfplotbarwidth,0.2em)};},}}

\graphicspath{{figures/}}
\usepackage{textcomp}
\usepackage[bookmarks=false]{hyperref}
\def\BibTeX{{\rm B\kern-.05em{\sc i\kern-.025em b}\kern-.08em
    T\kern-.1667em\lower.7ex\hbox{E}\kern-.125emX}}

\newcommand{\y}{\mathbf{y}}

\newcommand{\U}{\mathbf{U}}

\newcommand{\Phib}{\mathbf{\Phi}}

\newcommand{\setN}{\mathcal{N}}

\newcommand{\setCN}{\mathcal{CN}}

\newcommand{\Compl}{\mbox{$\mathbb{C}$}}
\newcommand{\Real}{\mbox{$\mathbb{R}$}}
\newcommand{\rmF}{\mathrm{F}}

\newcommand{\herm}{\mathrm{H}}

\renewcommand{\Re}{\mathrm{Re}}

\newcommand{\tran}{\mathrm{T}}

\definecolor{oulu_blue}{HTML}{23408F}
\definecolor{oulu_green}{HTML}{39B54A}

\definecolor{red}{rgb}{1,0,0}
\definecolor{red_magenta}{rgb}{1,0,0.5}
\definecolor{magenta}{rgb}{1,0,1}
\definecolor{blue_magenta}{rgb}{0.5,0,1}
\definecolor{blue}{rgb}{0,0,1}
\definecolor{blue_cyan}{rgb}{0,0.5,1}
\definecolor{cyan}{rgb}{0,0.75,0.75} 
\definecolor{green_cyan}{rgb}{0,1,0.5}
\definecolor{green}{rgb}{0,1,0}
\definecolor{green_yellow}{rgb}{0.375,0.75,0} 
\definecolor{yellow}{rgb}{1,1,0}
\definecolor{red_yellow}{rgb}{1,0.5,0}

\begin{acronym}
\acro{2D-MUSIC}{two-dimensional multiple signal classification}
\acro{AWGN}{additive white Gaussian noise}
\acro{BS}{base station}
\acro{CSI}{channel state information}
\acro{DL}{downlink}
\acro{DoF}{degree of freedom}
\acro{ESPRIT}{estimation of signal parameters by rotational invariance techniques}
\acro{FR3}{Frequency Range 3}
\acro{i.i.d.}{independent and identically distributed}
\acro{KKT}{Karush--Kuhn--Tucker}
\acro{LMI}{linear matrix inequality}
\acroplural{LMI}[LMIs]{linear matrix inequalities}
\acro{LoS}{line-of-sight}
\acro{LS}{least squares}
\acro{MF}{matched filtering}
\acro{MIMO}{multiple-input multiple-output}
\acro{mmWave}{millimeter wave}
\acro{MRT}{maximum-ratio transmission}
\acro{MUSIC}{multiple signal classification}
\acro{NLoS}{non-line-of-sight}
\acro{PDF}{probability density function}
\acro{QOL}{quadratic-over-linear}
\acro{RIS}{reconfigurable intelligent surface}
\acro{SAA}{sample-average approximation}
\acro{SCA}{successive convex approximation}
\acro{SDR}{semidefinite relaxation}
\acro{SE}{spectral efficiency}
\acro{SINR}{signal-to-interference-plus-noise ratio}
\acro{SLNR}{signal-to-leakage-and-noise ratio}
\acro{SNR}{signal-to-noise ratio}
\acro{sub-THz}{sub-terahertz}
\acro{sum-SE}{sum spectral efficiency}
\acro{THz}{terahertz}
\acro{ULA}{uniform linear array}
\acro{UL}{uplink}
\acro{XL}{extremely large-scale}
\acro{XL-MIMO}{extremely large-scale MIMO}
\acro{ZF}{zero forcing}
\end{acronym}
\newtheorem{proposition}{Proposition}
\title{Fairness-Oriented Stochastic Robust Beam Focusing for XL-MIMO Under Imperfect Localization}

\author{Nima Mozaffarikhosravi,~\IEEEmembership{Graduate Student Member,~IEEE},
Amirhossein Azarbahram,~\IEEEmembership{Member,~IEEE},
Prathapasinghe Dharmawansa,
and Italo Atzeni,~\IEEEmembership{Senior Member,~IEEE}%
\thanks{The authors are with the Centre for Wireless Communications, University of Oulu, Finland (e-mail: \{nima.mozaffari, amirhossein.azarbahram, prathapasinghe.kaluwadevage, italo.atzeni\}@oulu.fi). This work was supported by the Research Council of Finland (336449 Profi6, 348396 HIGH-6G, and 369116 6G~Flagship).}
}

\begin{document}

\maketitle
\begin{abstract}
Large-aperture arrays operating at high carrier frequencies significantly extend the near-field region around the base station, where channels strongly depend on the user locations. While this enables location-based beam focusing as a low-overhead alternative to conventional channel estimation, its performance is highly sensitive to localization errors. In this paper, we propose a stochastic robust beam-focusing design under imperfect localization. We model localization errors using given probability distributions and incorporate location uncertainty into a near-field channel model with line-of-sight and non-line-of-sight propagation, as well as incomplete scatterer knowledge. To promote fairness among users, we formulate a stochastic max-min signal-to-interference-plus-noise ratio optimization problem. We apply sample average approximation (SAA) and use successive convex approximation (SCA) to construct convex subproblems, which we solve using an iterative Karush–Kuhn–Tucker (KKT)-based procedure whose computational complexity scales linearly with the number of SAA samples. Numerical results demonstrate that the proposed SCA--KKT method achieves the same average worst-user rate as the CVX-based implementation while significantly reducing the runtime, particularly as the number of SAA samples increases. Moreover, the proposed method outperforms its non-robust counterpart and other baselines, with particularly pronounced gains under large localization errors, high transmit powers, and increased inter-user interference.
\end{abstract}

\section{Introduction}\label{sec:Introduction}

Emerging wireless applications, such as autonomous driving and smart cities, are expected to impose increasing demands on data rates, reliability, and spatial multiplexing. Building on the capacity gains of massive \ac{MIMO}, 6G-and-beyond systems are expected to exploit the frequency bands between the upper mid-band and the sub-THz range, where substantially wider bandwidths are available \cite{Italo2025_THz}. At these frequencies, smaller antenna dimensions enable the integration of more antennas into large-aperture arrays, supporting the evolution toward \ac{XL-MIMO} systems \cite{Emil2017_mMIMO}. The combination of larger apertures and shorter wavelengths extends the radiative near-field region around the \ac{BS}, conventionally delimited by the Fraunhofer distance, potentially to hundreds of meters \cite{Emil2025_Loc&Sense,Lei2025_Loc&Est}. Unlike traditional far-field beamforming based on the plane-wave assumption, near-field beamforming accounts for spherical wavefronts, enabling beam focusing in both angle and distance \cite{Emil2023_multiplexing}. This allows users at similar angles but different distances to be distinguished, providing additional opportunities for multi-user transmission and interference management \cite{Emil2023_multiplexing,Ram2024_Near_Beamforming}. Neglecting near-field effects can therefore result in significant performance losses \cite{Liu_Nearfield_Survey,Dai2022_TCOMChannel}.

Near-field propagation enables localization-based communications by allowing large-aperture arrays to infer user locations from spherical wavefronts \cite{Emil2025_Loc&Sense,Lei2025_Loc&Est}. In such scenarios, the \ac{BS} can combine estimated user locations with available environmental information to reconstruct the dominant channel components and focus the transmission or reception at desired spatial locations, providing a low-overhead alternative to conventional pilot-based \ac{CSI} acquisition \cite{Nima2025_WCL,Zhang2022_Beamfocusing,Ram2025_loc}. However, the nonlinear dependence of near-field channels on the user locations makes beam focusing sensitive to localization errors, which can shift the intended focal region, thereby reducing the received power and increasing interference at unintended locations~\cite{Lei2025_Loc&Est,Nima2025_WCL}. This sensitivity can become more pronounced for large-aperture arrays with narrow focal regions, motivating robust beam-focusing designs that account for user location uncertainty~\cite{Uchimura2026_DeterStoch}.

Robust transmission designs generally aim to maintain reliable performance under imperfect \ac{CSI}, with the formulation depending on how the uncertainty is modeled. Deterministic uncertainty sets naturally lead to worst-case formulations that protect against all admissible realizations, whereas probabilistic models support stochastic formulations based on average or outage performance \cite{Wang2009_WCRobust,Taotao2023_Robust_MaxMin,Uchimura2026_DeterStoch}. For localization-based near-field communications, the uncertainty can be modeled directly in the estimated user location and propagated through the channel model, capturing the dependence of channel reconstruction errors on the underlying geometry. This approach motivates stochastic beam-focusing designs that optimize communication performance over the distribution of possible user locations.

\subsection{Related Work}\label{sec:Related}

Near-field localization and sensing have recently received significant research attention as enablers of localization-based communications in \ac{XL-MIMO} systems. Recent methods for near-field localization and channel estimation are discussed in~\cite{Emil2025_Loc&Sense,Lei2025_Loc&Est,Ram2025_loc}. Localization methods based on near-field \ac{MUSIC} and \ac{ESPRIT} are developed in \cite{Huang1991_MUSIC2D,Friedlander2019_Localization, He2025_ESPRIT}, while more recent studies consider performance analysis, low-complexity processing, and \ac{RIS}-assisted localization \cite{Emil2025_MUSICAnalysis,Ram2024_ModifiedMUSIC,Dardari2022_LoSNLoSLoc}. However, these works mainly focus on acquiring the user location or channel parameters rather than accounting for the resulting localization errors in the beam-focusing design. Considering near-field transmission, \cite{Nima2025_WCL} proposes a localization-based beam-focusing approach as a low-overhead alternative to conventional pilot-based beam focusing and evaluates its sensitivity to localization accuracy.

Robust beamforming under imperfect \ac{CSI} has been extensively studied in the \ac{MIMO} literature~\cite{Wang2009_WCRobust,song2012_robust,Jafri2025_CellFreeRobustHBF,Taotao2023_Robust_MaxMin,Wang2026_RobustNF}. Robust beamforming designs under bounded channel uncertainty using convex optimization have been developed in \cite{Wang2009_WCRobust,song2012_robust}. Robust transmission has also been investigated for cooperative cell-free \ac{MIMO} systems with imperfect \ac{CSI} \cite{Jafri2025_CellFreeRobustHBF} and \ac{RIS}-assisted systems with user location uncertainty \cite{Taotao2023_Robust_MaxMin}. Considering robust near-field beam focusing, \cite{Jolly2026_UEuncertainty} adopts a specific Bessel-beam structure for near-field THz communications and optimizes its parameters under deterministic, Gaussian, and uniform user location uncertainty. To account for user location uncertainty and the resulting imperfect \ac{CSI} in beam focusing, \cite{Poorya2026_RobustElectromagnetic} analyzes geometry-based and optimization-based beam designs for a single-user, purely \ac{LoS} channel considering the maximization of the average received power, spectral efficiency, and worst-case \ac{SNR} under constant-modulus constraints. Furthermore, \cite{Uchimura2026_DeterStoch} develops deterministic and stochastic approaches to ergodic sum-rate maximization. In the stochastic approach, virtual \ac{CSI} realizations are generated using estimated user locations and localization error statistics for the \ac{LoS} components, while the \ac{NLoS} components rely on separately estimated channel parameters and their error statistics. The aforementioned robust beam-focusing designs primarily consider single-user scenarios or, in multi-user settings, address sum-rate maximization, leaving fairness-oriented multi-user transmission under user location uncertainty largely unexplored.

\subsection{Contributions}

Motivated by the need for fairness-oriented and computationally efficient beam-focusing designs under imperfect localization, we develop a stochastic robust beam-focusing framework for \ac{DL} \ac{XL-MIMO} systems that maximizes the worst-user average \ac{SINR}. Our contributions are summarized as follows:
\begin{itemize}[leftmargin=*]
\item We formulate the beam-focusing design as a stochastic max-min \ac{SINR} optimization problem that maximizes the minimum average \ac{SINR} among all users while accounting for user location uncertainty. Unlike the deterministic worst-case formulation in \cite{Nima2026_ConfRobustNF}, we assume that the probability distributions of the localization errors are available and optimize the beam-focusing vectors based on the resulting average \acp{SINR}. We consider a near-field channel model that accounts for both \ac{LoS} and \ac{NLoS} propagation, where the \ac{BS} has incomplete knowledge of the scatterers. The framework relies on estimated user locations and the corresponding localization error distributions, reducing the need for instantaneous \ac{CSI} acquisition.

\item Using \ac{SAA}, we approximate the stochastic max-min \ac{SINR} optimization problem by generating channel samples from the estimated user locations, the corresponding localization error distributions, and small-scale fading statistics. The resulting nonconvex problem is addressed using \ac{SCA}, where convex subproblems are constructed by introducing affine lower bounds on the quadratic-over-linear terms in the sampled \ac{SINR} constraints. We establish the monotonic convergence of the \ac{SCA} iterations as well as the convergence of the solutions of the \ac{SAA}-based approximation to those of the original problem. The proposed method is fundamentally different from that in \cite{Uchimura2026_DeterStoch}, which maximizes the ergodic sum rate using stochastic mini-batch updates with proximal regularization.

\item We derive an efficient iterative \ac{KKT}-based procedure to solve the convex \ac{SCA} subproblems. In particular, the dual variables associated with the sampled \ac{SINR} constraints are computed from the stationarity conditions, while the beam-focusing vectors are obtained in closed form. The dual variable controlling the transmit power constraint can be computed via a one-dimensional search (e.g., using bisection) that avoids repeated matrix inversions, while the dual variables associated with the sample-average \ac{SINR} constraints are updated using a projected gradient step. The computational complexity of the proposed method exhibits a linear dependence on the number of \ac{SAA} samples for fixed system dimensions and number of iterations.

\item We demonstrate through numerical results that the proposed \ac{SCA}--\ac{KKT} method achieves the same average worst-user rates as the CVX-based implementation while substantially reducing the runtime, with greater reductions as the number of \ac{SAA} samples grows. We further show that the proposed method outperforms its non-robust counterpart (which treats the estimated user locations as exact), \ac{LoS}-based \ac{ZF} and \ac{MRT}, and the statistical \ac{SLNR} beamforming design from~\cite{Sadek2007_SLNR} adapted to the considered scenario. The performance gains are particularly pronounced under large localization errors, high transmit power budgets, and strong inter-user interference. Moreover, the proposed method maintains its performance advantage under incomplete scatterer knowledge and across different numbers of users and \ac{BS} antennas.
\end{itemize}

\smallskip

\textit{\textbf{Outline.}}
The rest of the paper is organized as follows. Section~\ref{sec:System_model} introduces the system model and formulates the stochastic max-min \ac{SINR} optimization problem under user location uncertainty. Section~\ref{sec:Proposed_Solution} presents the proposed \ac{SCA}--\ac{KKT} beam-focusing design, whose convergence and computational complexity are analyzed in Section~\ref{sec:Complexity}. Section~\ref{sec:Numerical_results} presents extensive numerical results. Lastly, Section~\ref{Conclusion} provides some concluding remarks.

\smallskip

\textit{\textbf{Notations.}} Vectors and matrices are denoted by boldface lowercase and uppercase letters, respectively. The transpose, conjugate transpose, and conjugate operators are denoted by $(\cdot)^{\mathrm T}$, $(\cdot)^{\herm}$, and $(\cdot)^*$, respectively. The identity matrix of dimension $n$ is denoted by $\mathbf I_n$, whereas the all-zero matrix and all-one vector of proper dimensions are denoted by $\mathbf 0$ and $\mathbf 1$, respectively. $\mathbf A \succeq \mathbf 0$ indicates that the Hermitian matrix $\mathbf A$ is positive semidefinite. The Euclidean norm of a vector and the Frobenius norm of a matrix are denoted by $\|\cdot\|_2$ and $\|\cdot\|_{\rm F}$, respectively. The projection onto a set $\mathcal A$ is denoted by $\Pi_{\mathcal A}[\cdot]$. The sets of real, nonnegative real, and complex numbers are denoted by $\mathbb R$, $\mathbb R_{+}$, and $\mathbb C$, respectively. The real part and magnitude of a complex scalar are denoted by $\Re\{\cdot\}$ and $|\cdot|$, respectively, whereas $j=\sqrt{-1}$ is the imaginary unit. The expectation operator is denoted by $\mathbb E[\cdot]$. The circularly symmetric complex Gaussian distribution with zero mean and variance $\sigma^2$ is denoted by $\mathcal{CN}(0,\sigma^2)$.

\section{System Model and Problem Formulation}\label{sec:System_model}

In this section, we introduce the system model, including the channel and stochastic user location uncertainty models. Then, we formulate a stochastic max-min \ac{SINR} optimization problem that accounts for the resulting location-induced channel variations, building on the imperfect user location estimates available at the \ac{BS} and the assumed distributions of the localization errors.

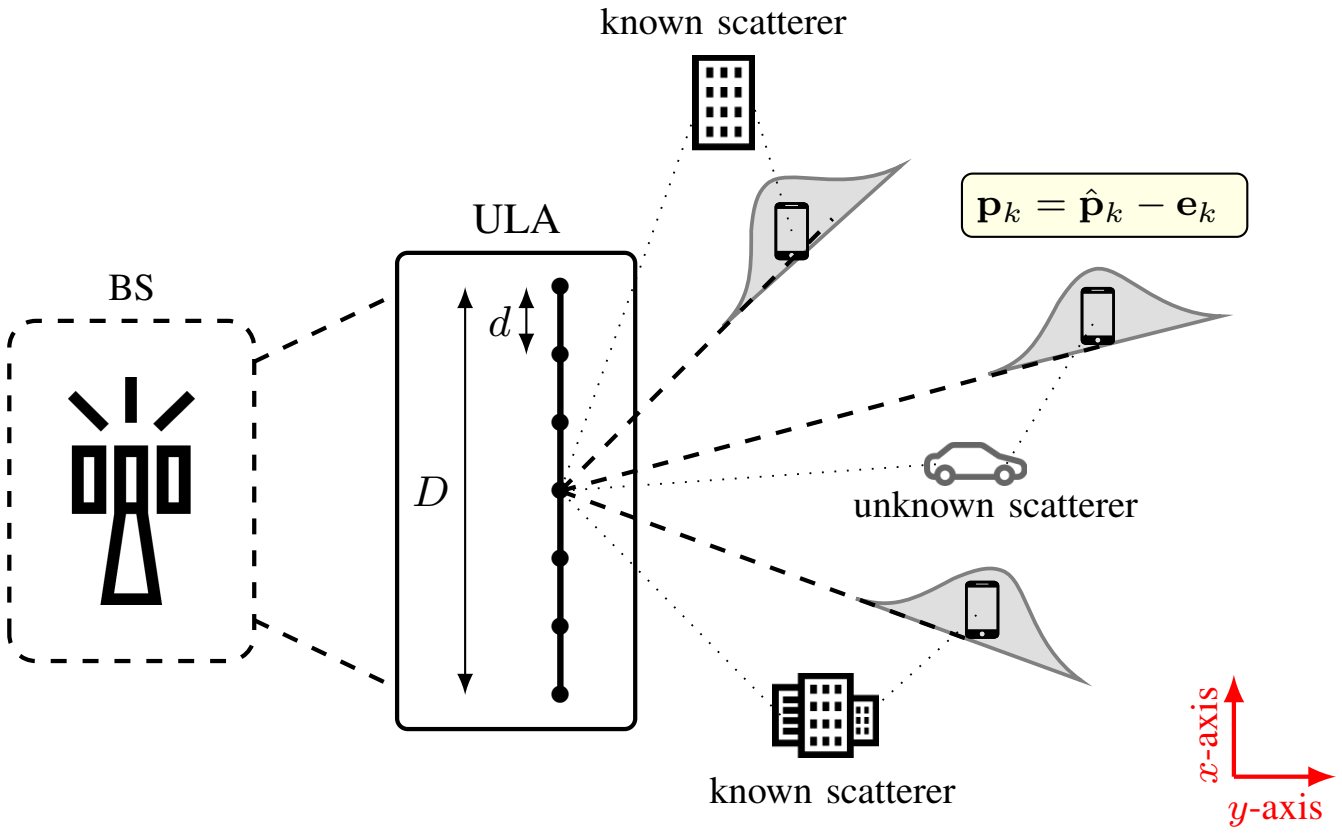
\begin{figure}[t]
\centering
\pgfdeclareimage{UE}{figures/fig_UE}
\pgfdeclareimage{BS}{figures/fig_BS}
\pgfdeclareimage{tree}{figures/tree_icon}
\pgfdeclareimage{buliding}{figures/building_icon}
\pgfdeclareimage{rock}{figures/small_rock_icon}

\begin{tikzpicture}[>=latex, scale=0.9, transform shape]
\small

\tikzset{
    loslink/.style={dashed,line width=0.8pt},
    nloslink/.style={dotted,line width=0.35pt}
}

\draw[->, thick, red] (4.95,-2.1) -- (4.95,-1.35)
node[midway, sloped, above, xshift=-2pt] {\footnotesize $x$-axis};

\draw[->, thick, red] (4.95,-2.1) -- (5.70,-2.1)
node[midway, sloped, below, xshift=-2pt] {\footnotesize $y$-axis};


\node[scale=0.10] at (-3.15,0)
{\pgfbox[center,center]{\pgfuseimage{BS}}};

\node at (-3.15,1.5) {\footnotesize BS};

\draw[dashed, thick, rounded corners=5pt] (-4.05,-1.25) rectangle (-2.25,1.25);

\draw[rounded corners=2pt, thick] (-1.2,-1.75) rectangle (0.55,1.75);

\draw[dashed, thick] (-2.25, 0.95) -- (-1.20, 1.45);
\draw[dashed, thick] (-2.25,-0.95) -- (-1.20,-1.45);

\node[above] at (-0.32,1.78) {ULA};

\draw[very thick] (0,-1.5) -- (0,1.5);

\foreach \y in {-1.5,-1,...,1.5} {
    \node at (0,\y) {$\bullet$};
}

\draw[<->, black] (-0.25,1) -- (-0.25,1.5)
node[midway, anchor=east] {$d$};

\draw[<->, black] (-0.70,-1.5) -- (-0.70,1.5)
node[midway, anchor=east] {$D$};


\newcommand{\erroricon}[3]{%
\begin{scope}[shift={(#1,#2)}, scale=0.4, rotate=#3]

    \draw[gray] (-2.2,0) -- (2.2,0);

    \path[
        fill=gray!25,
        draw=gray,
        line width=0.7pt
    ]
        (-2.2,0)
        .. controls (-1.5,0.04) and (-1.2,0.33) .. (-0.65,0.95)
        .. controls (-0.25,1.33) and (-0.05,1.4) .. (0.15,1.4)
        .. controls (0.65,1.4) and (1.05,0.32) .. (2.2,0)
        -- cycle;

\end{scope}
}

\erroricon{1.85}{2*tan(42)+0.75}{42}
\erroricon{3}{3*tan(-20)+0.55}{-20}
\erroricon{4}{4*tan(15)+0.60}{14}


\draw[loslink] (0,0) -- (2,{2*tan(45)});
\draw node[scale=0.015] (UE_1) at (1.7,{2.12*tan(42)})
{\pgfbox[center,center]{\pgfuseimage{UE}}};

\draw[loslink] (0,0) -- (3,{3*tan(-20)});
\draw node[scale=0.015] (UE_2) at (3.1,{2.4*tan(-20)})
{\pgfbox[center,center]{\pgfuseimage{UE}}};

\draw[loslink] (0,0) -- (4,{4*tan(15)});
\draw node[scale=0.015] (UE_3) at (3.95,{4.8*tan(15)})
{\pgfbox[center,center]{\pgfuseimage{UE}}};

\coordinate (BLDpos) at (1.20,2.85);
\coordinate (treepos) at (1.95,-1.65);
\coordinate (ROCKpos) at (3.05,0.20);

\coordinate (BLDwest) at (1.00,2.80);
\coordinate (BLDeast) at (1.43,2.80);

\coordinate (treewest) at (1.62,-1.65);
\coordinate (treeeast) at (2.30,-1.60);

\coordinate (ROCKwest) at (2.82,0.20);
\coordinate (ROCKeast) at (3.28,0.20);


\draw[nloslink] (0,0) -- (BLDwest);
\draw[nloslink] (0,0) -- (treewest);
\draw[nloslink] (0,0) -- (ROCKwest);

\draw[nloslink] (BLDeast) -- (UE_1);
\draw[nloslink] (treeeast) -- (UE_2);
\draw[nloslink] (ROCKeast) -- (UE_3);

\node[scale=0.015] at (UE_1.center)
{\pgfbox[center,center]{\pgfuseimage{UE}}};

\node[scale=0.015] at (UE_2.center)
{\pgfbox[center,center]{\pgfuseimage{UE}}};

\node[scale=0.015] at (UE_3.center)
{\pgfbox[center,center]{\pgfuseimage{UE}}};


\node[scale=0.2] (BLD) at (BLDpos)
{\pgfbox[center,center]{\pgfuseimage{buliding}}};

\node[scale=0.2] (tree) at (treepos)
{\pgfbox[center,center]{\pgfuseimage{tree}}};

\node[scale=0.18, opacity=0.60] (ROCK) at (ROCKpos)
{\pgfbox[center,center]{\pgfuseimage{rock}}};


\node[
    font=\footnotesize,
    align=center
] at (1.2,3.45)
{known scatterer};

\node[
    font=\footnotesize,
    align=center
] at (2,-2.20)
{known scatterer};

\node[
    font=\footnotesize,
    align=center
] at (3.2,-0.1)
{unknown scatterer};

\node[
    draw,
    rounded corners=2pt,
    fill=yellow!10,
    align=left,
    inner sep=3pt
] at (4.0,2.1) {%
\footnotesize $\mathbf p_k=\hat{\mathbf p}_k-\mathbf e_k$
};

\end{tikzpicture}
\caption{Considered system model under user location uncertainty.}
\label{fig:system_model}
\end{figure}

We consider a \ac{DL} \ac{XL-MIMO} system where a \ac{BS} equipped with $M$ antennas simultaneously serves $K \ll M$ single-antenna users. The propagation environment comprises a \ac{LoS} component and $L$ scatterers, as depicted in Fig.~\ref{fig:system_model}. Linear transmit beamforming is employed at the \ac{BS}, where $\U =[\mathbf u_{1}, \ldots,\mathbf u_{K}] \in \mathbb C^{M \times K}$ denotes the beamforming matrix and $\mathbf u_k \in \Compl^{M \times 1}$ is the beamforming vector dedicated to user~$k$. Assuming zero-mean, mutually uncorrelated, unit-power transmitted data symbols, the transmit power is constrained as $\|\U\|_{\rmF}^{2} \le P_{\textrm{BS}}$, where $P_{\textrm{BS}} > 0$ is the transmit power budget. The \ac{DL} channel of user~$k$ is denoted by $\mathbf h_k \in \mathbb C^{M \times 1}$.
Accordingly, the instantaneous \ac{SINR} of user~$k$ is given by
\begin{align}
\gamma_k(\U) =
\frac{|\mathbf h_k^{\herm}\mathbf u_k|^2}
{\sum_{j\neq k}|\mathbf h_k^{\herm}\mathbf u_j|^2 + \sigma_k^2},
\label{eq:true_sinr}
\end{align}
where $\sigma_k^2$ is the \ac{AWGN} power.

Without loss of generality, we consider a two-dimensional Cartesian setting where the \ac{BS} is located at $(0, 0)$ and the location of user~$k$ is denoted by $\mathbf p_k = [x_k, y_k]^\tran \in \mathbb R^2$.

\subsection{Near-Field Channel Model}\label{sec:Near-field_channel}

Assume that the \ac{BS} is equipped with a \ac{ULA} with antenna spacing
$d$ and total length $D=(M-1)d$. Denote the carrier frequency by
$f_\textrm{c}$ and the corresponding wavelength by
$\lambda_\textrm{c}=\frac{c}{f_\textrm{c}}$, where $c$ is the speed of
light in vacuum. We assume that the carrier frequency, the \ac{ULA} length, and the user and scatterer locations are such that both the users and the scatterers are in the near-field region of the \ac{BS}, delimited by the Fraunhofer distance $R_\textrm{F}=\frac{2D^2}{\lambda_\textrm{c}}$~\cite{Emil2023_multiplexing}.

For a generic location $\mathbf p=[x,y]^{\tran}\in\Real^2$, the distance from the
$m$-th antenna of the \ac{BS} to $\mathbf p$ is given by
\begin{align}
r_m(\mathbf p)
=
\sqrt{(x-\delta_m d)^2+y^2},
\label{eq:antenna_location_distance}
\end{align}
with
$\delta_m=\frac{2m-M-1}{2}$,
$m=1,\ldots,M$. Accordingly, the near-field steering vector
corresponding to $\mathbf p$ is defined as
\begin{align}
\mathbf b(\mathbf p)
=
\begin{bmatrix}
e^{-j\frac{2\pi}{\lambda_\textrm{c}}
(r_1(\mathbf p)-\|\mathbf p\|_2)}
\\[-2mm]
\vdots
\\
e^{-j\frac{2\pi}{\lambda_\textrm{c}}
(r_{M}(\mathbf p)-\|\mathbf p\|_2)}
\end{bmatrix}
\in
\mathbb C^{M\times 1}.
\label{eq:steering_vector_cartesian}
\end{align}
We consider a general near-field channel model with \ac{LoS} and \ac{NLoS} propagation, where the latter follows a clustered multipath model \cite[Ch.~5.6.1]{Emil2024_MultiAntenna}. The scatterers are indexed by the set $\mathcal L=\{1,\ldots,L\}$, with the $\ell$-th scatterer located at $\mathbf s_\ell=[x_\ell^{\textrm{s}},y_\ell^{\textrm{s}}]^{\tran}\in\Real^2$. Without loss of generality, we assume that the $L$ scatterers are common to all users. Let $r_\ell^{\textrm{s}}=\|\mathbf s_\ell\|_2$ denote the distance between the center of the \ac{ULA} at the \ac{BS} and the $\ell$-th scatterer, and let $r_{k,\ell}^{\textrm{s}}=\|\mathbf p_k-\mathbf s_\ell\|_2$ denote the distance between the $\ell$-th scatterer and user~$k$. Considering a common pathloss factor across the array elements for each propagation path, as in \cite{Dai2022_TCOMChannel}, the \ac{DL} channel
of user~$k$ is modeled as
\begin{align}
\mathbf h_k(\mathbf p_k,\mathbf g_k)
&=
\underbrace{
\frac{\lambda_\textrm{c}}
{4\pi\|\mathbf p_k\|_2}
e^{-j\frac{2\pi}{\lambda_\textrm{c}}\|\mathbf p_k\|_2}
\mathbf b(\mathbf p_k)
}_{\textrm{LoS}} \notag \\
& \phantom{=} \ +
\underbrace{
\sum_{\ell=1}^{L}
g_{k,\ell}
e^{-j\frac{2\pi}{\lambda_\textrm{c}}
(r_\ell^{\textrm{s}}+r_{k,\ell}^{\textrm{s}})}
\mathbf b(\mathbf s_\ell)
}_{\textrm{NLoS}},
\label{channel}
\end{align}
where $\mathbf g_k=[g_{k,1},\ldots,g_{k,L}]^{\mathrm T} \in \Compl^{L}$ collects the small-scale fading coefficients of the \ac{NLoS} paths of user~$k$. Each small-scale fading coefficient is modeled as $g_{k,\ell}\sim\setCN(0,\beta_{k,\ell}^2)$, where the variance is obtained from the two-hop propagation model as \cite[Ch.~1.1]{Emil2024_MultiAntenna}
\begin{align}
\beta_{k,\ell}^2
&=
\underbrace{
\frac{A_\ell}{4\pi(r_\ell^{\textrm{s}})^2}
}_{\substack{\textrm{1st hop:} \\ \textrm{BS$\to$scatterer}}}
\underbrace{
\bigg(
\frac{\lambda_\textrm{c}}
{4\pi r_{k,\ell}^{\textrm{s}}}
\bigg)^2
}_{\substack{\textrm{2nd hop:} \\ \textrm{scatterer$\to$user}}}
=
\frac{
\lambda_\textrm{c}^{2} A_\ell
}{
(4\pi)^3
(r_\ell^{\textrm{s}}r_{k,\ell}^{\textrm{s}})^2
}.
\label{eq:nlos_path_gain_cartesian}
\end{align}
In the first hop from the \ac{BS} to the $\ell$-th scatterer, $A_\ell\in\mathbb R_{+}$ denotes its mean bistatic radar cross section, and thus $\frac{A_\ell}{4\pi(r_\ell^{\textrm{s}})^2}$ represents the equivalent coupling factor between an ideal isotropic \ac{BS} antenna element and the scatterer located at distance $r_\ell^{\textrm{s}}$. In the second hop from the scatterer to the user, we have assumed that the latter is equipped with an ideal isotropic antenna.\footnote{The propagation phases associated with the two hops are explicitly retained in \eqref{channel} to preserve the geometry-dependent phase variation between different points in space, although they can be statistically absorbed into $g_{k,\ell}$. Moreover, the model can be extended to capture more detailed \ac{NLoS} contributions by incorporating frequency-dependent reflection coefficients, as considered in \cite{Nima2025_WCL}.} 

Among all scatterers, we assume that those indexed by the set $\bar{\mathcal L}\subseteq\mathcal L$, with $\bar L = |\bar{\mathcal L}|$, are fixed and their locations are perfectly known at the \ac{BS}, for example through available environmental information. The remaining scatterers are moving or time-varying, and their locations are unknown and not explicitly tracked by the \ac{BS}. While all $L$ scatterers contribute to the true channel in \eqref{channel}, only the fixed ones in $\bar{\mathcal L}$ will be considered in Section~\ref{sec:Problem} when generating channel samples for beam-focusing design. For these scatterers, since the true user locations are unknown, the \ac{BS} will estimate the small-scale fading variances by evaluating \eqref{eq:nlos_path_gain_cartesian} at the estimated user locations.

\subsection{User Location Uncertainty Model and Problem Formulation}\label{sec:Problem}

The \ac{BS} is assumed to have access to an estimated location for each user and the probability distribution of the corresponding localization error, irrespective of how these inputs are obtained. For example, the estimated user locations can be acquired using established localization algorithms such as \ac{MUSIC} and \ac{ESPRIT} \cite{Ram2025_loc}, whereas the corresponding error distribution may be specified using the statistical properties of the localization algorithm, measurement data, or analytical error models. The estimated location of user~$k$ is modeled as
\begin{align}
\hat{\mathbf p}_k
=
\mathbf p_k
+
\mathbf e_k
\in\Real^2,
\label{Estimated_location}
\end{align}
where $\mathbf e_k=[e_{k,x},e_{k,y}]^{\tran}\in\Real^2$ is a random vector representing the localization error in Cartesian coordinates, with given but otherwise arbitrary distribution. To promote fairness among users, we aim to design the transmit beam-focusing vectors at the \ac{BS} to maximize the minimum average \ac{SINR} among all users, where the average is taken over the localization errors and small-scale fading coefficients. This formulation results in the stochastic max-min \ac{SINR} optimization problem
\begin{align}
\begin{array}{cl}
\displaystyle \underset{\U}{\mathrm{maximize}}
& \displaystyle \min_{k=1,\ldots,K}
\mathbb{E}_{\mathbf e_k,\mathbf g_k}
\big[\gamma_k(\U)\big] \\
\mathrm{s.t.}
& \|\U\|_{\mathrm F}^{2} \leq P_{\textrm{BS}}.
\end{array}
\label{eq:stochastic_maxmin}
\end{align}
We refer to the objective in \eqref{eq:stochastic_maxmin} as \textit{worst-user average \ac{SINR}}.

The expectations in \eqref{eq:stochastic_maxmin} may not admit tractable closed-form expressions due to the nonlinear dependence of the \ac{SINR} on the localization errors through the near-field channel and the distribution of these errors. Therefore, we employ \ac{SAA} to approximate each expectation by an empirical average over independently generated localization error and small-scale fading samples \cite[Ch.~5]{Shapiro2014_StochasticProgramming}, \cite{Liu2016_SAA_ChanceSINR}. Specifically, for each user $k$, we draw $N$ independent localization error samples $\{\mathbf e_{k,n}\}_{n=1}^{N}$ from the assumed localization error distribution, where the $n$-th localization error sample induces the user location sample
\begin{align}
\mathbf p_{k,n}
=
\hat{\mathbf p}_k-\mathbf e_{k,n}.
\label{eq:Sample_loc}
\end{align}
Following the channel model in Section~\ref{sec:Near-field_channel}, for each $\mathbf p_{k,n}$, we generate small-scale fading samples $\{ g_{k,n,\ell} \}_{\ell\in\bar{\mathcal L}}$ only for the fixed scatterers with known locations, with variances $\{ \beta_{k,n,\ell} \}_{\ell\in\bar{\mathcal L}}$ computed from \eqref{eq:nlos_path_gain_cartesian} using $\mathbf p_{k,n}$ and the known scatterer locations. The channel sample $\mathbf h_{k,n} = \mathbf h_k(\mathbf p_{k,n},\mathbf g_{k,n})$ is then constructed following \eqref{channel}, considering only these known scatterers.\footnote{Unlike the successive mini-batch updates employed in \cite{Uchimura2026_DeterStoch}, the proposed method keeps the channel samples fixed throughout the optimization. This allows us to establish monotonic convergence for the resulting finite-sample objective, as shown in Section~\ref{subsec:convergence_analysis}.} Finally, the sampled \ac{SINR} of user~$k$ resulting from the $n$-th channel sample is given by
\begin{align}
\gamma_{k,n}(\U)
&=
\frac{
\big|(\mathbf h_{k,n})^{\herm}\mathbf u_k\big|^2
}{
\displaystyle
\sum_{j\ne k}
\big|(\mathbf h_{k,n})^{\herm}\mathbf u_j\big|^2
+
\sigma_k^2
}.
\label{sampled_SINR}
\end{align}

\section{Proposed \ac{SCA}-\ac{KKT} Beam-Focusing Design}
\label{sec:Proposed_Solution}

In this section, we address the stochastic max-min \ac{SINR} optimization problem in \eqref{eq:stochastic_maxmin} using the \ac{SAA} approach introduced in Section~\ref{sec:Problem}. Given the estimated user locations $\{ \hat{\mathbf p}_k \}$ and the corresponding localization error distributions, we replace each expectation in \eqref{eq:stochastic_maxmin} with an empirical average over $N$ samples. The resulting \ac{SAA}-based approximation is given by
\begin{align}
\begin{array}{cl}
\displaystyle \underset{\U,\gamma}{\mathrm{maximize}}
& \displaystyle \gamma \\
\mathrm{s.t.}
& \displaystyle \frac{1}{N}\sum_{n=1}^{N}
\gamma_{k,n}(\U) \geq \gamma,
\quad \forall k, \\
& \|\U\|_{\mathrm F}^{2} \leq P_{\textrm{BS}}.
\end{array}
\label{eq:saa_problem_u}
\end{align}
where $\gamma \geq 0$ is an auxiliary variable representing a common lower bound on the users' sample-average \acp{SINR}. Since each sampled \ac{SINR} in \eqref{sampled_SINR} is a fractional function of the beam-focusing vectors, \eqref{eq:saa_problem_u} is non-convex.

To solve the \ac{SAA}-based approximation in \eqref{eq:saa_problem_u}, we develop an iterative \ac{SCA}--\ac{KKT} method with outer \ac{SCA} and inner \ac{KKT} iterations indexed by $t$ and $s$, respectively. At each outer iteration, we linearize the non-convex constraints around the current \ac{SCA} operating point and solve the resulting convex subproblem through an iterative KKT-based procedure. Once the inner loop converges, we evaluate the sampled \acp{SINR} and update the operating point for the next outer iteration. The outer and inner iterations are detailed in Sections~\ref{sec:Outer_iter} and \ref{sec:inner_iter}, respectively. For $N \to \infty$ and $\bar{L} = L$, the solutions returned by the proposed method solving \eqref{eq:saa_problem_u} approach the set of stationary points of the original problem in \eqref{eq:stochastic_maxmin}, as established in Section~\ref{subsec:convergence_analysis}.

\subsection{Outer \ac{SCA} Iterations}\label{sec:Outer_iter}

For the outer \ac{SCA} iterations, we begin by introducing a lower-bound constraint on each sampled \ac{SINR} as
\begin{align}
\sum_{i\neq k}
\mathbf u_i^{\herm}
\mathbf H_{k,n}
\mathbf u_i
+
\sigma_k^2
\le
\frac{
\mathbf u_k^{\herm}
\mathbf H_{k,n}
\mathbf u_k
}{
\eta_{k,n}
},
\label{eq:qol_sinr_constraint}
\end{align}
with
\begin{align}
\mathbf H_{k,n}
=
\mathbf h_{k,n}
(\mathbf h_{k,n})^{\herm} \in \mathbb C^{M \times M}
\label{eq:sample_channel_matrix}
\end{align}
and where the auxiliary variable $\eta_{k,n}>0$ represents the lower bound on $\gamma_{k,n}(\U)$. Then, we reformulate \eqref{eq:saa_problem_u} as
\begin{subequations}
\label{eq:saa_problem_eta_u}
\begin{align}
\underset{\U,\gamma,\{\eta_{k,n}\}}{\mathrm{maximize}} & \quad \gamma
\\
\mathmakebox[\widthof{$\mathrm{maximize}$}][c]{\mathrm{s.t.}} & \quad \frac{1}{N}
\sum_{n=1}^{N}
\eta_{k,n}
\ge
\gamma,
\quad
\forall k,
\\
& \quad \sum_{i\neq k}
\mathbf u_i^{\herm}
\mathbf H_{k,n}
\mathbf u_i
+
\sigma_k^2
\le
\underbrace{
\frac{
\mathbf u_k^{\herm}
\mathbf H_{k,n}
\mathbf u_k
}{
\eta_{k,n}
}
}_{= q_{k,n}(\mathbf u_k,\eta_{k,n})},
\quad
\forall k,n, \label{eq:saa_problem_eta_u_sampledSINR}
\\
& \quad \|\U\|_{\rm F}^{2}
\le
P_{\textrm{BS}}.
\end{align}
\end{subequations}
Since $\mathbf H_{k,n}$ in \eqref{eq:sample_channel_matrix} is positive semidefinite, the right-hand side of each sampled \ac{SINR} constraint in \eqref{eq:saa_problem_eta_u_sampledSINR}, denoted by $q_{k,n}(\mathbf u_k,\eta_{k,n})$, is a quadratic-over-linear function and is jointly convex in $(\mathbf u_k,\eta_{k,n})$ for $\eta_{k,n}>0$. At the $t$-th outer iteration, the \ac{SCA} operating point is determined by $\U^{(t-1)} = [\mathbf u_{1}^{(t-1)}, \ldots, \mathbf u_{K}^{(t-1)}] \in \Compl^{M \times K}$ and $\eta_{k,n}^{(t-1)} =\gamma_{k,n}(\U^{(t-1)}) > 0$, $\forall k,n$, which denote the beam-focusing matrix obtained in the previous iteration and the corresponding sampled \acp{SINR} from \eqref{sampled_SINR}, respectively.

To facilitate the subsequent \ac{KKT} derivation, we replace the positive auxiliary variable $\eta_{k,n}$ with an unrestricted variable $\widetilde{\eta}_{k,n}\in\mathbb R$ and denote the first-order approximation of $q_{k,n} (\mathbf u_k,\widetilde{\eta}_{k,n})$ around the current operating point by
\begin{align}
\widehat q_{k,n}^{(t)}
(\mathbf u_k,\widetilde{\eta}_{k,n})
=&
\,
\frac{
2\Re\big\{
(\mathbf u_k^{(t-1)})^{\herm}
\mathbf H_{k,n}
\mathbf u_k
\big\}
}{
\eta_{k,n}^{(t-1)}
}
\nonumber\\
&
-
\frac{
(\mathbf u_k^{(t-1)})^{\herm}
\mathbf H_{k,n}
\mathbf u_k^{(t-1)}
}{
(\eta_{k,n}^{(t-1)})^2
}
\widetilde{\eta}_{k,n}.
\label{eq:qol_lower_bound}
\end{align}
For $\widetilde{\eta}_{k,n}>0$, \eqref{eq:qol_lower_bound} is a global lower bound on $q_{k,n}(\mathbf u_k,\widetilde{\eta}_{k,n})$ and coincides with it at the operating point. For $\widetilde{\eta}_{k,n}\leq0$, the lower-bound condition on the sampled \ac{SINR} is automatically satisfied, as we have $\gamma_{k,n}(\U)\geq0\geq\widetilde{\eta}_{k,n}$. Hence, replacing the right-hand side of \eqref{eq:qol_sinr_constraint} by $\widehat q_{k,n}^{(t)} (\mathbf u_k,\widetilde{\eta}_{k,n})$ allows to approximate \eqref{eq:saa_problem_eta_u} as
\begin{subequations}
\label{eq:qol_joint_sca_subproblem}
\begin{align}
\underset{\U,\gamma,\{\widetilde{\eta}_{k,n}\}}{\mathrm{maximize}}
&
\quad
\gamma
\\
\mathmakebox[\widthof{$\mathrm{maximize}$}][c]{\mathrm{s.t.}}
&
\quad
\gamma
-
\frac{1}{N}
\sum_{n=1}^{N}
\widetilde{\eta}_{k,n}
\le
0,
\quad
\forall k
\longrightarrow
\{\lambda_k\}, \label{eq:qol_joint_sca_subproblem_sample-averageSINR}
\\
&
\quad
\sum_{i\neq k}
\mathbf u_i^{\herm}
\mathbf H_{k,n}
\mathbf u_i
+
\sigma_k^2
-
\widehat q_{k,n}^{(t)}
(\mathbf u_k,\widetilde{\eta}_{k,n})
\le
0, \nonumber \\
& \hspace{3.2cm}
\forall k,n
\longrightarrow
\{\rho_{k,n}\}, \label{eq:qol_joint_sca_subproblem_sampledSINR}
\\
&
\quad
\|\U\|_{\rm F}^{2}
\le
P_{\textrm{BS}}. \label{eq:qol_joint_sca_subproblem_power}
\longrightarrow
\nu,
\end{align}
\end{subequations}
where \eqref{eq:saa_problem_eta_u_sampledSINR} is replaced by the linearized sampled \ac{SINR} constraints in \eqref{eq:qol_joint_sca_subproblem_sampledSINR}. Although each \ac{SCA} subproblem in \eqref{eq:qol_joint_sca_subproblem} can be solved using a general-purpose convex solver like CVX \cite{cvx}, the formulation contains $KN$ sampled \ac{SINR} variables and the corresponding constraints, increasing the computational and memory requirements of interior-point methods as the number of samples grows \cite{boyd2004_convex, Liu2016_SAA_ChanceSINR}. We therefore derive an iterative \ac{KKT}-based procedure to solve \eqref{eq:qol_joint_sca_subproblem}, as described next in Section~\ref{sec:inner_iter}. For this purpose, \eqref{eq:qol_joint_sca_subproblem} also shows the dual variables associated with each constraint.

\subsection{Inner KKT Iterations}\label{sec:inner_iter}
At the $t$-th outer iteration, with fixed \ac{SCA} operating point $\big({\U}^{(t-1)},\{{\eta}_{k,n}^{(t-1)}\}\big)$, \eqref{eq:qol_joint_sca_subproblem} is convex and satisfies Slater's condition, as established later in Section~\ref{subsec:convergence_analysis}. Hence, strong duality holds, and the \ac{KKT} conditions are necessary and sufficient for optimality \cite[Ch.~5]{boyd2004_convex}. We exploit these conditions to develop an iterative \ac{KKT}-based procedure that computes the optimal dual variables for \eqref{eq:qol_joint_sca_subproblem} and recovers the corresponding optimal beam-focusing vectors.

Let $\{\lambda_k\}$, $\{\rho_{k,n}\}$, and $\nu$ denote the nonnegative dual variables associated with the sample-average \ac{SINR} constraints in \eqref{eq:qol_joint_sca_subproblem_sample-averageSINR}, linearized sampled \ac{SINR} constraints in \eqref{eq:qol_joint_sca_subproblem_sampledSINR}, and transmit power constraint in \eqref{eq:qol_joint_sca_subproblem_power}, respectively. For given values of these dual variables, the Lagrangian of \eqref{eq:qol_joint_sca_subproblem} is
\begin{align}
& \mathscr{L} \big(\U,\gamma,\{\widetilde{\eta}_{k,n}\};\{\lambda_k\},\{\rho_{k,n}\},\nu\big) \nonumber \\
& = -\gamma + \sum_{k=1}^{K} \lambda_k \bigg(\gamma -\frac{1}{N} \sum_{n=1}^{N} \widetilde{\eta}_{k,n} \bigg) \nonumber \\
& \phantom{=} \ + \sum_{k=1}^{K} \sum_{n=1}^{N} \rho_{k,n} \bigg(\sum_{i\neq k} \mathbf u_i^{\herm} \mathbf H_{k,n} \mathbf u_i + \sigma_k^2 - \widehat q_{k,n}^{(t)}(\mathbf u_k, \widetilde{\eta}_{k,n}) \bigg) \nonumber \\
& \phantom{=} \ + \nu \bigg( \sum_{k=1}^{K} \|\mathbf u_k\|_2^2 - P_{\textrm{BS}} \bigg).
\label{eq:qol_lagrangian}
\end{align}
At the $s$-th inner iteration, we use $\{\lambda_k\}$ from the previous inner iteration to compute $\{\rho_{k,n}\}$. Then, we compute the beam-focusing vectors together with $\nu$ satisfying the transmit power constraint. Finally, we update $\{\lambda_k\}$ to satisfy the sample-average \ac{SINR} constraints with equality. These computations and updates are detailed below, where the superscript $(t,s)$ indicates that a variable is computed at the $t$-th outer and $s$-th inner iterations.

\smallskip

\textit{Computation of $\{ \rho_{k,n} \}$.} The dual variables $\{ \rho_{k,n} \}$ control the linearized sampled \ac{SINR} constraints in \eqref{eq:qol_joint_sca_subproblem_sampledSINR}. Based on \eqref{eq:qol_lower_bound}, the stationarity condition with respect to $\widetilde{\eta}_{k,n}$ is given by
\begin{align}
& \frac{\partial}{\partial \widetilde{\eta}_{k,n}} \mathscr{L} \big( \U, \gamma, \{ \widetilde{\eta}_{k,n} \}; \{ \lambda_k^{(t, s-1)} \}, \{ \rho_{k,n} \}, \nu \big) \nonumber \\
& = - \frac{\lambda^{(t,s-1)}_k}{N} + \rho_{k,n} \frac{(\mathbf u_k^{(t-1)})^{\herm} \mathbf H_{k,n} \mathbf u_k^{(t-1)}}{({\eta}_{k,n}^{(t-1)})^2} = 0, \label{eq:qol_eta_stationarity}
\end{align}

which yields
\begin{align}
\rho_{k,n}^{(t,s)}
=
\frac{
\lambda_k^{(t,s-1)}
({\eta}_{k,n}^{(t-1)})^2
}{
N (\mathbf u_k^{(t-1)})^{\herm}\mathbf H_{k,n}\mathbf u_k^{(t-1)}
}.
\label{eq:qol_rho_update_nested}
\end{align}

\textit{Computation of $\mathbf u_{k}$.} Using the derivatives
\begin{align} \frac{\partial}{\partial \mathbf u_{k}^{*}}(\mathbf u_{k}^{\herm}\mathbf H_{i,n}\mathbf u_{k})
& =\mathbf H_{i,n}\mathbf u_{k},
\label{eq:qol_quad_derivative}
\\
\frac{\partial}{\partial \mathbf u_{k}^{*}}\widehat q_{k,n}^{(t)}(\mathbf u_{k},\widetilde{\eta}_{k,n})
&= \frac{1}{{\eta}_{k,n}^{(t-1)}}\mathbf H_{k,n}{\mathbf u}_{k}^{(t-1)},
\label{eq:qol_qhat_u_derivative}
\end{align}
(see, e.g., \cite{Hjorungnes2007_derivative}) the stationarity condition with respect to $\mathbf u_{k}^{*}$ is given by
\begin{align}
& \frac{\partial}{\partial \mathbf{u}_{k}^{*}} \mathscr{L} \big( \U, \gamma, \{ \widetilde{\eta}_{k,n} \}; \{ \lambda_{k}^{(t, s-1)} \}, \{ \rho_{k,n}^{(t,s)} \}, \nu \big) \nonumber \\
& = (\nu \mathbf{I}_{M} + \mathbf{\Upsilon}_{k}^{(t,s)}) \mathbf{u}_{k} - \boldsymbol{\zeta}_{k}^{(t,s)} = \mathbf 0, \label{eq:qol_u_stationarity}
\end{align}
with
\begin{align}
\mathbf \Upsilon_{k}^{(t,s)}
&=
\sum_{i\neq k}
\sum_{n=1}^{N}
\rho_{i,n}^{(t,s)}
\mathbf H_{i,n}
\in \mathbb{C}^{M\times M},
\label{eq:qol_B_matrix}
\\
\boldsymbol{\zeta}_{k}^{(t,s)}
&=
\sum_{n=1}^{N}
\frac{
\rho_{k,n}^{(t,s)}
}{
{\eta}_{k,n}^{(t-1)}
}
\mathbf H_{k,n}
{\mathbf u}_{k}^{(t-1)}
\in \mathbb{C}^{M\times 1}.
\label{eq:qol_b_vector}
\end{align}
Then, the beam-focusing vector of user~$k$ for a fixed $\nu$ is given by
\begin{align}
\mathbf u_{k}^{\star,(t,s)}
=
(
\mathbf \Upsilon_{k}^{(t,s)}
+
\nu \mathbf I_M
)^{-1}
\boldsymbol{\zeta}_{k}^{(t,s)},
\label{eq:qol_beamformer_update_nested}
\end{align}
where $\nu$ is determined in the next step.

\smallskip

\textit{Computation of $\nu$.} The dual variable $\nu$ controls the transmit power constraint in \eqref{eq:qol_joint_sca_subproblem_power} and enters each beam-focusing vector through \eqref{eq:qol_beamformer_update_nested}. For the considered problem, the solution uses the whole transmit power budget. Hence, we compute $\nu^{(t,s)}$ such that \eqref{eq:qol_beamformer_update_nested} satisfies
\begin{align}
\sum_{k=1}^{K}
\|
\mathbf u_{k}^{\star,(t,s)}
\|_2^2
=
P_{\textrm{BS}},
\label{eq:qol_active_power}
\end{align}
e.g., via one-dimensional bisection. To avoid inverting the matrix in \eqref{eq:qol_beamformer_update_nested} at each bisection update of $\nu^{(t,s)}$, we exploit the eigendecomposition of the positive semidefinite matrix $\mathbf\Upsilon_k^{(t,s)}$, which can be written as
\begin{align}
\mathbf \Upsilon_{k}^{(t,s)}
=
\mathbf \Omega_{k}^{(t,s)}
\mathbf \Phib_{k}^{(t,s)}
(\mathbf  \Omega_{k}^{(t,s)})^{\herm}.
\label{eq:qol_B_eigendecomposition}
\end{align}
Substituting \eqref{eq:qol_B_eigendecomposition} and $\nu^{(t,s)}$ into \eqref{eq:qol_beamformer_update_nested}, the optimal beam-focusing vector can be computed as
\begin{align}
\mathbf u_k^{\star,(t,s)}
=
\mathbf \Omega_{k}^{(t,s)}
(
\Phib_{k}^{(t,s)}
+
\nu^{(t,s)} \mathbf I_M
)^{-1}
(\mathbf \Omega_{k}^{(t,s)})^{\herm}
\boldsymbol{\zeta}_{k}^{(t,s)},
\label{eq:qol_eigendecomposition_update}
\end{align}
and the corresponding beam-focusing matrix is obtained as $\U^{\star,(t,s)} = [ \mathbf u_{1}^{\star,(t,s)}, \ldots, \mathbf u_{K}^{\star,(t,s)} ] \in \mathbb{C}^{M\times K}$. Therefore, $\mathbf\Upsilon_k^{(t,s)}$, its eigendecomposition, and $\boldsymbol\zeta_k^{(t,s)}$ are computed only once per inner iteration, whereas each bisection update of $\nu^{(t,s)}$ requires only diagonal matrix operations to evaluate the beam-focusing power.

\smallskip

\textit{Update of $\{ \lambda_{k} \}$.} The dual variables $\{ \lambda_{k} \}$ control the sample-average \ac{SINR} constraints in \eqref{eq:qol_joint_sca_subproblem_sample-averageSINR}. The stationarity condition with respect to $\gamma$ gives
\begin{align}
& \frac{\partial}{\partial \gamma} \mathscr{L} \big( \U^{\star,(t,s)}, \gamma, \{ \widetilde{\eta}_{k,n} \}; \{ \lambda_{k}^{(t,s-1)} \}, \{ \rho_{k,n}^{(t,s)} \}, \nu^{(t,s)} \big) \nonumber \\
& = \sum_{k=1}^{K}\lambda^{(t,s-1)}_k - 1 = 0 \Longrightarrow \sum_{k=1}^{K}\lambda^{(t,s-1)}_k=1,
\end{align}
i.e., $\boldsymbol{\lambda}^{(t,s-1)} = [\lambda^{(t,s-1)}_1,\ldots,\lambda^{(t,s-1)}_K]^{\tran} \in \Real_{+}^{K}$ belongs to the standard simplex
\begin{align}
\mathcal D
=
\{
\boldsymbol{\chi}\in\Real_{+}^{K}:
\mathbf 1^{\tran}\boldsymbol{\chi}=1
\}.
\label{eq:qol_lambda_set}
\end{align}
Enforcing each linearized sampled \ac{SINR} constraints with equality, we compute
\begin{align}
\widetilde{\eta}_{k,n}^{(t,s)}
= \, &
\frac{
({\eta}_{k,n}^{(t-1)})^2}{(\mathbf u_k^{(t-1)})^{\herm}
\mathbf H_{k,n}
\mathbf u_k^{(t-1)}}
\bigg(
\frac{
2\Re\big\{
({\mathbf u}_k^{(t-1)})^{\herm}
\mathbf H_{k,n}
\mathbf u_k^{\star,(t,s)}
\big\}
}{{\eta}_{k,n}^{(t-1)}}
\nonumber\\
&
-
\sum_{i\neq k}
(\mathbf u_i^{\star,(t,s)})^{\herm}
\mathbf H_{k,n}
\mathbf u_i^{\star,(t,s)}
-
\sigma_k^2
\bigg),
\label{eq:qol_surrogate_eta_update}
\end{align}
and define
\begin{align}
\widetilde{\eta}_{k}^{(t,s)}
&=
\frac{1}{N}
\sum_{n=1}^{N}
\widetilde{\eta}_{k,n}^{(t,s)}, \quad \widetilde{\boldsymbol{\eta}}^{(t,s)}
=
[
\widetilde{\eta}_{1}^{(t,s)},
\ldots,
\widetilde{\eta}_{K}^{(t,s)}
]^{\tran} \in \Real^{K}, \label{eq:qol_surrogate_eta} \\
\widetilde{\gamma}^{(t,s)}
& =
\min_{k=1,\ldots,K}
\widetilde{\eta}_{k}^{(t,s)}.
\label{eq:qol_surrogate_gamma}
\end{align}
The derivative of the Lagrangian with respect to $\lambda_k^{(t,s-1)}$, with \eqref{eq:qol_surrogate_gamma} used in place of $\gamma$, is given by
\begin{align}
& \frac{\partial}{\partial\lambda_k^{(t,s-1)}} \mathscr{L} \big( \U^{\star,(t,s)}, \widetilde{\gamma}^{(t,s)}, \{ \widetilde{\eta}_{k,n}^{(t,s)} \}; \nonumber \\
& \{ \lambda_{k}^{(t,s-1)} \}, \{ \rho_{k,n}^{(t,s)} \}, \nu^{(t,s)} \big) = \widetilde{\gamma}^{(t,s)} - \widetilde{\eta}_{k}^{(t,s)}. \label{eq:lambda_update}
\end{align}
Finally, we obtain $\boldsymbol{\lambda}^{(t,s)}$ via a projected gradient step as \cite[Sec.~8.5]{Beck2017_FirstOrder}
\begin{align}
\boldsymbol{\lambda}^{(t,s)} = \Pi_{\mathcal D} \big[\boldsymbol{\lambda}^{(t,s-1)} + \mu_s (\widetilde{\gamma}^{(t,s)}\mathbf 1-\widetilde{\boldsymbol{\eta}}^{(t,s)})\big],
\label{eq:qol_lambda_update_nested}
\end{align}
where the direction is determined by the residuals in \eqref{eq:lambda_update}, $\mu_s>0$ is the step size, and the projection is onto the standard simplex in \eqref{eq:qol_lambda_set}. Then, $\boldsymbol{\lambda}^{(t,s)}$ is used as a starting point in the next inner iteration $s+1$.

\smallskip

\textit{Update of the \ac{SCA} operating point.} The inner loop terminates when the changes in $\widetilde{\gamma}^{(t,s)}$ and $\boldsymbol{\lambda}^{(t,s)}$ between consecutive inner iterations fall below prescribed tolerances. Denote the index of the last inner iteration within the $t$-th outer iteration by $s_t$ and fix $\U^{(t)}=\U^{\star,(t,s_t)}$. Each sampled \ac{SINR} achieved by $\U^{(t)}$ is evaluated as
\begin{align}
\eta_{k,n}^{(t)}
=
\gamma_{k,n}(\U^{(t)}),
\label{eq:qol_actual_eta_update}
\end{align}
yielding the worst-user sample-average \ac{SINR}
\begin{align}
\gamma^{(t)}
=
\min_{k=1,\ldots,K}
\frac{1}{N}
\sum_{n=1}^{N}
\eta_{k,n}^{(t)}.
\label{eq:qol_actual_gamma_update}
\end{align}
The resulting $\big( \U^{(t)}, \{\eta_{k,n}^{(t)}\} \big)$ serve as operating point for the next outer iteration $t+1$, while the dual variables associated with the sample-average \ac{SINR} constraints are initialized using their final values from the current inner loop, i.e., $\boldsymbol{\lambda}^{(t+1,0)}=\boldsymbol{\lambda}^{(t,s_t)}$.

The proposed \ac{SCA}--\ac{KKT} method to solve the \ac{SAA}-based approximation in \eqref{eq:saa_problem_u} is summarized in Algorithm~\ref{alg:nested_qol_sca_kkt}. Its convergence and complexity are analyzed next in Section~\ref{sec:Complexity}.

\begin{algorithm}[t]
\small
\SetAlCapFnt{\small}
\SetAlCapNameFnt{\small}
\caption{Proposed \ac{SCA}-\ac{KKT} beam-focusing design}
\label{alg:nested_qol_sca_kkt}

\textbf{Input:} Estimated user locations $\{\hat{\mathbf p}_k\}$,
localization error distributions,
number of \ac{SAA} samples $N$,
\ac{AWGN} powers $\sigma_k^2$,
transmit power budget $P_{\textrm{BS}}$,
step sizes $\{\mu_s\}$, tolerances $\epsilon_{\gamma}$,
$\epsilon_{\widetilde{\gamma}}$, and
$\epsilon_{\boldsymbol{\lambda}}$.

\textbf{Output:} Beam-focusing matrix $\mathbf U$.

\textbf{Initialization:} Generate the user location samples $\{ \mathbf p_{k,n} \}$ and obtain the corresponding channel samples $\{ \mathbf h_{k,n} \}$. Initialize $\U^{(0)}$, $\gamma^{(0)}$, and $\{ \eta_{k,n}^{(0)} \}$.

Set $t\gets0$ and $\Delta_{\gamma}\gets\infty$\;

\While{$\Delta_{\gamma}>
\epsilon_{\gamma}$}{

    Set $t\gets t+1$\;

    \eIf{$t=1$}{
    Set $\boldsymbol{\lambda}^{(t,0)}
    \gets \frac{1}{K}\mathbf 1$\;
    }{
        Set $\boldsymbol{\lambda}^{(t,0)}
        \gets\boldsymbol{\lambda}^{(t-1,s_{t-1})}$\;
    }

    Set $s\gets0$ and
    $\Delta_{\widetilde{\gamma}},
    \Delta_{\boldsymbol{\lambda}}\gets\infty$\;

    \While{$\Delta_{\widetilde{\gamma}}>
    \epsilon_{\widetilde{\gamma}}$
    \textbf{or}
    $\Delta_{\boldsymbol{\lambda}}>
    \epsilon_{\boldsymbol{\lambda}}$}{

        Set $s\gets s+1$\;

        Compute $\{ \rho_{k,n}^{(t,s)} \}$ using
        \eqref{eq:qol_rho_update_nested}\;

        Compute $\{ \mathbf\Upsilon_k^{(t,s)} \}$ and
        $\{ \boldsymbol{\zeta}_k^{(t,s)} \}$ using
        \eqref{eq:qol_B_matrix}--\eqref{eq:qol_b_vector}, select $\nu^{(t,s)}$ through bisection satisfying
        \eqref{eq:qol_active_power}, and update
        $\{\mathbf u_k^{\star,(t,s)}\}$
        using \eqref{eq:qol_eigendecomposition_update}\;

        Compute $\{ \widetilde{\eta}_{k,n}^{(t,s)} \}$, $\{ \widetilde{\eta}_k^{(t,s)} \}$, and
        $\widetilde{\gamma}^{(t,s)}$ using
        \eqref{eq:qol_surrogate_eta_update}--\eqref{eq:qol_surrogate_gamma} and update $\boldsymbol{\lambda}^{(t,s)}$ using
        \eqref{eq:qol_lambda_update_nested}\;

        Set
        $\Delta_{\boldsymbol{\lambda}}
        \gets
        \|\boldsymbol{\lambda}^{(t,s)}
        -\boldsymbol{\lambda}^{(t,s-1)}\|_2$\;

        \eIf{$s=1$}{
            Set $\Delta_{\widetilde{\gamma}}
            \gets\infty$\;
        }{
            Set
            $\Delta_{\widetilde{\gamma}}
            \gets
            \dfrac{
            |\widetilde{\gamma}^{(t,s)}
            -\widetilde{\gamma}^{(t,s-1)}|
            }{
            \max\{1,
            |\widetilde{\gamma}^{(t,s-1)}|\}
            }$\;
        }
    }

    Set $s_t\gets s$ and
    $\U^{(t)}\gets\U^{\star,(t,s_t)}$\;

    Compute $\{ \eta_{k,n}^{(t)} \}$ and $\gamma^{(t)}$ using
    \eqref{eq:qol_actual_eta_update}--\eqref{eq:qol_actual_gamma_update}\;

    Set $\Delta_{\gamma}
    \gets
    \dfrac{|\gamma^{(t)}-\gamma^{(t-1)}|}
    {\max\{1,|\gamma^{(t-1)}|\}}$\;
}

\Return{$\mathbf \U^{(t)}$}\;
\end{algorithm}

\section{Convergence and Complexity analysis}\label{sec:Complexity}
In this section, we analyze the convergence and computational complexity of the proposed \ac{SCA}-\ac{KKT} beam-focusing design.

\subsection{Convergence Analysis}
\label{subsec:convergence_analysis}

Here, we show that: \textit{1)}~the inner \ac{KKT} iterations converge to a solution of each \ac{SCA} subproblem in \eqref{eq:qol_joint_sca_subproblem}; \textit{2)}~the objective values generated by the outer \ac{SCA} iterations converge and every accumulation point of the beam-focusing iterates satisfies the \ac{KKT} conditions of the \ac{SAA}-based approximation in \eqref{eq:saa_problem_u}; and \textit{3)}~for $N \to \infty$ and $\bar{L} = L$, the solutions returned by the proposed method for the \ac{SAA}-based approximation in \eqref{eq:saa_problem_u} approach the set of stationary points of the original stochastic max-min \ac{SINR} optimization problem in \eqref{eq:stochastic_maxmin}. The convergence behavior is also evaluated numerically in Section~\ref{sec:Numerical_results}.

\smallskip

\textit{1) Inner \ac{KKT} iterations.} At the $t$-th outer iteration, with fixed \ac{SCA} operating point $\big(\U^{(t-1)},\{\eta_{k,n}^{(t-1)}\}\big)$, \eqref{eq:qol_joint_sca_subproblem} is convex since $\mathbf H_{k,n}$ is positive semidefinite and $\widehat q_{k,n}^{(t)} (\mathbf u_k,\widetilde{\eta}_{k,n})$ is affine. Furthermore, it is straightforward to prove that \eqref{eq:qol_joint_sca_subproblem} satisfies Slater's condition (i.e., it admits a strictly feasible point), ensuring strong duality and making the \ac{KKT} conditions necessary and sufficient for optimality \cite[Ch.~5]{boyd2004_convex}. For instance, consider a feasible operating point satisfying $\| \U^{(t-1)} \|_{\rm F}^2 \leq P_{\textrm{BS}}$, with $\eta_{k,n}^{(t-1)}=\gamma_{k,n}(\U^{(t-1)})>0$, $\forall k,n$, and set $\widetilde{\eta}_{k,n}=\eta_{k,n}^{(t-1)}-\tau_{1}$, with $\tau_{1} \in (0, \min_{k,n}\eta_{k,n}^{(t-1)})$. Since \eqref{eq:qol_lower_bound} is tight at the operating point, we have
\begin{align}
&\widehat q_{k,n}^{(t)}
\big(\mathbf u_k^{(t-1)},\widetilde{\eta}_{k,n}\big)
-\sum_{i\neq k}
(\mathbf u_i^{(t-1)})^{\herm}
\mathbf H_{k,n}\mathbf u_i^{(t-1)}
-\sigma_k^2
\nonumber\\
&=
\tau_{1}
\frac{
(\mathbf u_k^{(t-1)})^{\herm}
\mathbf H_{k,n}\mathbf u_k^{(t-1)}
}{
(\eta_{k,n}^{(t-1)})^2
}
>0,
\end{align}
and thus the linearized sampled \ac{SINR} constraints are strictly satisfied. Furthermore, choosing
\begin{align}
\gamma
=
\tau_{2} \bigg(
\min_{k=1,\ldots,K}
\frac{1}{N}\sum_{n=1}^{N}\widetilde{\eta}_{k,n} \bigg)
>0,
\end{align}
with $\tau_{2} \in (0,1)$, strictly satisfies the sample-average \ac{SINR} constraints. Lastly, setting $\U=(1-\tau_{3})\U^{(t-1)}$, with sufficiently small $\tau_{3} \in (0,1)$, strictly satisfies the transmit power constraint while preserving the linearized sampled \ac{SINR} constraints (with strict inequality) by continuity. Having demonstrated that strong duality holds for \eqref{eq:qol_joint_sca_subproblem}, we turn to establishing the convergence of the iterative \ac{KKT}-based procedure presented in Section~\ref{sec:inner_iter}. For a given $\boldsymbol{\lambda}^{(t,s-1)}$, the computations in \eqref{eq:qol_rho_update_nested}--\eqref{eq:qol_surrogate_gamma} ensure the minimization of the Lagrangian with respect to the primal variables and satisfy the complementary slackness conditions associated with the sampled \ac{SINR} and transmit power constraints. Then, the convergence of the inner \ac{KKT} iterations reduces to that of the projected gradient steps in \eqref{eq:qol_lambda_update_nested}, which is formalized in the following proposition.

\begin{proposition} \label{prop:conv_inner}
For a fixed \ac{SCA} operating point $\big(\U^{(t-1)},\{\eta_{k,n}^{(t-1)}\}\big)$, suppose that the primal and dual variables computed for a given $\boldsymbol{\lambda}^{(t,s-1)}$ are uniquely determined and depend continuously on $\boldsymbol{\lambda}^{(t,s-1)}$. Then, for sufficiently small step sizes $\{\mu_s\}$, the projected gradient steps in \eqref{eq:qol_lambda_update_nested} converge to a primal-dual solution of \eqref{eq:qol_joint_sca_subproblem}.
\end{proposition}

\begin{IEEEproof}
See Appendix~\ref{app:conv_inner}.
\end{IEEEproof}

\smallskip

\textit{2) Outer \ac{SCA} iterations.} The convergence of the outer \ac{SCA} iterations is formalized in the following proposition.

\begin{proposition} \label{prop:conv_outer}
Assume that the initial operating point $\big( \U^{(0)}, \{ \eta_{k,n}^{(0)} \}\big)$ is feasible for \eqref{eq:saa_problem_eta_u}, with $\eta_{k,n}^{(0)} = \gamma_{k,n} (\U^{(0)}) > 0$, $\forall k, n$. Assume that, at the $t$-th outer iteration, each \ac{SCA} subproblem in \eqref{eq:qol_joint_sca_subproblem} is solved to optimality and that resulting $\U^{(t)}$ is used as operating point for the next subproblem. Then: a)~the sequence of worst-user sample-average \ac{SINR} values $\{ \gamma^{(t)} \}$ in \eqref{eq:qol_actual_gamma_update} is nondecreasing and converges; and b)~every accumulation point of the beam-focusing iterates, paired with its worst-user sample-average \ac{SINR}, satisfies the \ac{KKT} conditions of \eqref{eq:saa_problem_u}, and no such accumulation point yields a local minimum of the worst-user sample-average \ac{SINR} subject to the transmit power constraint.
\end{proposition}

\begin{IEEEproof}
See Appendix~\ref{app:conv_outer}.
\end{IEEEproof}

\smallskip

\textit{3) \ac{SAA}-based approximation.} The convergence of the solutions of \eqref{eq:saa_problem_u} to the set of stationary points of \eqref{eq:stochastic_maxmin} for $N \to \infty$ and $\bar{L} = L$ is formalized in the following proposition.

\begin{proposition}\label{prop:conv_SAA}
For $N\to\infty$ and $\bar{L} = L$, under independently generated channel samples with finite second moments, the sample-average \acp{SINR} in \eqref{eq:saa_problem_u} converge uniformly with probability one to the corresponding expectations in \eqref{eq:stochastic_maxmin}, since the transmit power constraint defines a compact feasible set and the sampled \acp{SINR} are continuous in $\U$ \cite[Sec.~5.1]{Shapiro2014_StochasticProgramming}. Consequently, based on \cite[Sec.~5.2.1, Thm.~5.12]{Shapiro2014_StochasticProgramming}, the solutions of \eqref{eq:saa_problem_u} approach the set of stationary points of \eqref{eq:stochastic_maxmin}.
\end{proposition}

\subsection{Computational Complexity Analysis}

Here, we analyze the computational complexity of the proposed method following the steps in Algorithm~\ref{alg:nested_qol_sca_kkt}. Let $I_{\textrm{out}}$ denote the number of outer \ac{SCA} iterations, $s_t$ the number of inner \ac{KKT} iterations at the $t$-th outer iteration, and $I_{\nu}^{(t,s)}$ the number of bisection iterations required to compute $\nu$ at the $t$-th outer and $s$-th inner iteration. Moreover, recall that $M$, $K$, and $N$ denote the numbers of \ac{BS} antennas, users, and \ac{SAA} samples, respectively.

At the $t$-th outer iteration, computing $\{\mathbf h_{k,n}^{\herm}\mathbf u_k^{(t-1)}\}$ in \eqref{eq:qol_lower_bound} requires $\mathcal O(KMN)$ operations. At the $s$-th inner iteration, computing $\{\rho_{k,n}^{(t,s)}\}$ in \eqref{eq:qol_rho_update_nested} requires $\mathcal O(KN)$ operations. Computing $\{\mathbf\Upsilon_k^{(t,s)}\}$ in \eqref{eq:qol_B_matrix} requires $\mathcal O(KM^2N)$ operations for constructing the full sum over $i$ and $\mathcal O(KM^2)$ operations to remove the $k$-th term. Computing $\{\boldsymbol{\zeta}_k^{(t,s)}\}$ in \eqref{eq:qol_b_vector} requires $\mathcal O(KMN)$ operations if the sums $\big\{ \sum_{n=1}^{N} \frac{1}{\eta_{k,n}^{(t-1)}} \mathbf H_{k,n} {\mathbf u}_{k}^{(t-1)} \big\}$ are constructed once at the beginning of the $t$-th outer iteration, which requires $\mathcal O(KM^{2}N)$ operations. The eigendecompositions in \eqref{eq:qol_B_eigendecomposition} require $\mathcal O(KM^3)$ operations \cite{Golub2013_MatrixComputations}, while determining $\nu^{(t,s)}$ as in \eqref{eq:qol_eigendecomposition_update} requires $\mathcal O(I_{\nu}^{(t,s)}KM)$ operations. Computing $\{\widetilde{\eta}_{k,n}^{(t,s)}\}$ in \eqref{eq:qol_surrogate_eta_update} requires $\mathcal O(K^2MN)$ operations. Lastly, the projection in \eqref{eq:qol_lambda_update_nested} requires $\mathcal O(K\log K)$ operations \cite{Duchi2008_SimplexProjection}, which can be omitted. Neglecting the one-time construction of the channel matrices, the overall complexity order is
\begin{align}
& \mathcal O\bigg(I_{\textrm{out}}(KMN + KM^{2}N)+\sum_{t=1}^{I_{\textrm{out}}} \bigg(s_t(KN + KM^2N \nonumber\\
& + KM^{2} + KMN +KM^3+K^2MN)+\sum_{s=1}^{s_{t}}I_{\nu}^{(t,s)}KM\bigg)\bigg).
\label{eq:proposed_complexity_full}
\end{align}
For simplicity, let $\bar I_{\textrm{in}}=\frac{1}{I_{\textrm{out}}}\sum_{t=1}^{I_{\textrm{out}}}s_t$ denote the average number of inner iterations. For $M\gg K$ and small $\{ I_{\nu}^{(t,s)} \}$, the computation and eigendecomposition of $\{\mathbf\Upsilon_k^{(t,s)}\}$ dominate the remaining operations and \eqref{eq:proposed_complexity_full} simplifies to
\begin{align}
\mathcal O\big(I_{\textrm{out}}\bar I_{\textrm{in}}
(KM^2N+KM^3)\big),
\label{eq:proposed_complexity_large_m}
\end{align}
where the first term scales linearly with the number of \ac{SAA} samples.

For comparison, the CVX-based implementation solves each convex \ac{SCA} subproblem using an interior-point solver. As discussed in Section~\ref{sec:inner_iter}, the formulation includes $KN$ sampled \ac{SINR} variables and the corresponding constraints, in addition to the beam-focusing variables and other constraints. Interior-point methods require repeated factorizations of the associated \ac{KKT} systems, whose dimensions increase with the problem size. The computational cost of these factorizations depends on the dimensions and sparsity structure of the resulting systems \cite{Andersen2003_ConicOptimization,Andersen2011_InteriorPoint}. Therefore, the exact computational complexity depends on the conic reformulation and the underlying solver implementation. The resulting computational cost is evaluated numerically in Section~\ref{sec:Numerical_results}.

\section{Numerical Results}\label{sec:Numerical_results}

In this section, we evaluate the performance of the proposed \ac{SCA}--\ac{KKT} beam-focusing design. First, we investigate the convergence behavior and computational efficiency, including its scalability with the number of \ac{SAA} samples. We then evaluate the performance against the transmit power budget, user location uncertainty, number of fixed scatterers with known locations, and numbers of users and \ac{BS} antennas.

Existing robust beam-focusing designs are generally not directly applicable as baselines to the considered scenario. For example, as discussed in Section~\ref{sec:Related}, \cite{Uchimura2026_DeterStoch} considers a different optimization objective, whereas \cite{Poorya2026_RobustElectromagnetic} differs in both the system model and optimization objective. We thus compare the proposed \ac{SCA}--\ac{KKT} method with: its non-robust counterpart, which employs the same approach based on outer \ac{SCA} and inner \ac{KKT} iterations but treats the estimated user locations as exact, averaging only over independently generated small-scale fading samples; \ac{LoS}-based \ac{MRT} and \ac{ZF}, which construct the beam-focusing vectors using only the \ac{LoS} channels corresponding to the estimated user locations (since the small-scale fading coefficients are unavailable); and the statistical \ac{SLNR} beamforming design from~\cite{Sadek2007_SLNR} adapted to the considered scenario, which constructs sample covariance matrices from the reconstructed channels and determines the beam-focusing directions by maximizing the \ac{SLNR} of each user, with equal power allocation. The \ac{MRT} solution is also used to initialize the proposed method, unless otherwise stated. In addition, the CVX-based implementation is used as a reference to validate the solutions and assess the computational advantage of the proposed method.

The performance is evaluated in terms of the \textit{average worst-user rate}, defined as
\begin{align}
R_{\textrm{min}}
&= \frac{1}{\bar{N}}
\sum_{\bar{n}=1}^{\bar{N}}
\log_2\bigg(
1+\min_{k=1,\ldots,K}
\frac{1}{N_{\textrm{eval}}}
\sum_{n \in \setN_{\bar{n}}}
\gamma_{k,n}\big(\U(\bar{n})\big)
\bigg),
\label{eq:worst_user_mapped_rate}
\end{align}
where $\bar{N}$ denotes the number of independent system realizations varying the user and scatterer locations, $\setN_{\bar{n}}$ indexes the independent evaluation samples generated for the $\bar{n}$-th realization varying localization errors and small-scale fading, with $|\setN_{\bar{n}}| = N_{\textrm{eval}}$, $\forall \bar{n}$, and $\U(\bar{n})$ is the beam-focusing matrix obtained for the $\bar{n}$-th realization. The evaluation samples in $\{\setN_{\bar{n}}\}$ are generated independently of the $N$ \ac{SAA} samples used for beam-focusing design. While for each \ac{SAA} sample the channels are constructed using only the $\bar{L}$ known scatterers, the performance is evaluated over the true channels containing all $L$ scatterers.

\subsection{Simulation Setup}

We assume that the \ac{BS} is equipped with a \ac{ULA} with antenna spacing $d = \frac{\lambda_{\textrm{c}}}{2}$ and set the carrier frequency to $f_{\textrm{c}}=15$~GHz. Unless otherwise stated, we consider $M=128$ \ac{BS} antennas, yielding a Fraunhofer distance of $R_{\textrm{F}}\approx161.3$~m, $K=3$ users, transmit power budget of $P_{\textrm{BS}}=20$~dBW, and $L=8$ scatterers, of which $\bar L=4$ have locations known at the \ac{BS}. We consider $\bar{N}=100$ independent system realizations, each with $N=100$ \ac{SAA} samples and $N_{\textrm{eval}}=3000$ evaluation samples.

For each system realization, the estimated distances and broadside angles of the users are drawn uniformly from $[0.2R_{\textrm{F}},0.8R_{\textrm{F}}]$ and $[-60^\circ,60^\circ]$, respectively, subject to a minimum inter-user distance of $\frac{R_{\textrm{F}}}{6}$ to avoid nearly co-located users. The distances and broadside angles of the scatterers are drawn uniformly from $[0.1R_{\textrm{F}},0.45R_{\textrm{F}}]$ and $[-60^\circ,60^\circ]$, respectively. To avoid assuming specific scatterer shapes and dimensions, we generate the small-scale fading coefficients of the \ac{NLoS} paths with standard deviations $\{ \beta_{k,\ell} \}$ drawn uniformly from $[-125,-105]$~dB: this interval was chosen by examining the path gains expressed by \eqref{eq:nlos_path_gain_cartesian} for user and scatterer locations within the specified ranges, while varying $A_\ell$ to account for scatterers of different sizes, such that the aggregate \ac{NLoS} power remains non-negligible. The channel vectors are then obtained from \eqref{channel} and scaled by a common factor to satisfy $\frac{1}{K}\sum_{k=1}^{K}\|\mathbf h_k(\hat{\mathbf p}_k,\mathbf g_k)\|_2^2=1$, corresponding to unit average power per channel vector. Under this normalization, and setting the \ac{AWGN} powers to $\sigma_k^2=1$, $\forall k$, serving each user individually with the full transmit power budget $P_{\textrm{BS}}$ using \ac{MRT} with perfect \ac{CSI} yields an average received \ac{SNR} of $P_{\textrm{BS}}$ across users. This provides a reference for interpreting the transmit power levels, while the actual \ac{SINR}s depend on the system configuration and beam-focusing design.

To model anisotropic and distance-dependent user location uncertainty, we define the radial (distance) and tangential (angle) unit vectors for each user~$k$ as
\begin{align}
\mathbf v_{k,\textrm{r}}
&= \frac{\hat{\mathbf p}_k}{\|\hat{\mathbf p}_k\|_2}
=
\begin{bmatrix}
v_{k,\textrm{r},x}\\
v_{k,\textrm{r},y}
\end{bmatrix},
&
\mathbf v_{k,\textrm{t}}
&=
\begin{bmatrix}
-v_{k,\textrm{r},y}\\
v_{k,\textrm{r},x}
\end{bmatrix}.
\label{eq:radial_tangential_vectors}
\end{align}
respectively, and model the localization error covariance matrix as
\begin{align}
\mathbf C_k
&=
[\mathbf v_{k,\textrm{r}},\,\mathbf v_{k,\textrm{t}}]
\begin{bmatrix}
\xi_{\textrm{r},k}^{2} & 0 \\
0 & \xi_{\textrm{t}}^{2}
\end{bmatrix}
[\mathbf v_{k,\textrm{r}},\,\mathbf v_{k,\textrm{t}}]^{\tran} \in \mathbb R^{2\times 2}.
\label{eq:radial_tangential_covariance}
\end{align}
The radial and tangential error components are uncorrelated, with variances $\xi_{\textrm{r},k}^{2}$ and $\xi_{\textrm{t}}^{2}$, respectively, where the radial error variance depends on the estimated user distance and the tangential error variance is assumed identical for all users. Transforming these components into Cartesian coordinates generally induces correlation between the $x$- and $y$-components of the localization error. We set the radial error standard deviation as $\xi_{\textrm{r},k} = \xi_{\textrm{r,ref}}\big(\frac{\|\hat{\mathbf p}_k\|_2}{r_{\textrm{ref}}} \big)^{\alpha}$, where $\alpha$ is the distance-scaling exponent and $\xi_{\textrm{r,ref}}$ is the radial error standard deviation at the reference distance $r_{\textrm{ref}}=0.2R_{\textrm{F}}$. Unless otherwise stated, we set $\xi_{r,\mathrm{ref}}=1.5$~m,
$\xi_t=0.25\xi_{r,\mathrm{ref}}$, and $\alpha=2$, with the
latter motivated by the distance-dependent localization behavior
reported in \cite{Nima2025_WCL}, making the radial error variance
proportional to the fourth power of the estimated distance.\footnote{For the considered truncated Gaussian model, approximately 68\% of the localization errors lie within one radial error standard deviation. For example, considering $\xi_{\textrm{r,ref}}=1.5$~m and $\alpha=2$, the radial error standard deviations at the minimum and maximum estimated distances of $0.2R_{\textrm{F}}\approx32.3$~m and $0.8R_{\textrm{F}}\approx129.0$~m are $1.5$~m and $24$~m, respectively.} The localization errors are drawn from a zero-mean Gaussian distribution with covariance $\mathbf C_k$. The radial and tangential error components are then truncated to within three times their respective standard deviations to exclude unrealistically large localization errors. This distribution is adopted for numerical evaluation, while the proposed method accommodates arbitrary localization error distributions from which independent samples can be generated.

\subsection{Convergence and Runtime}

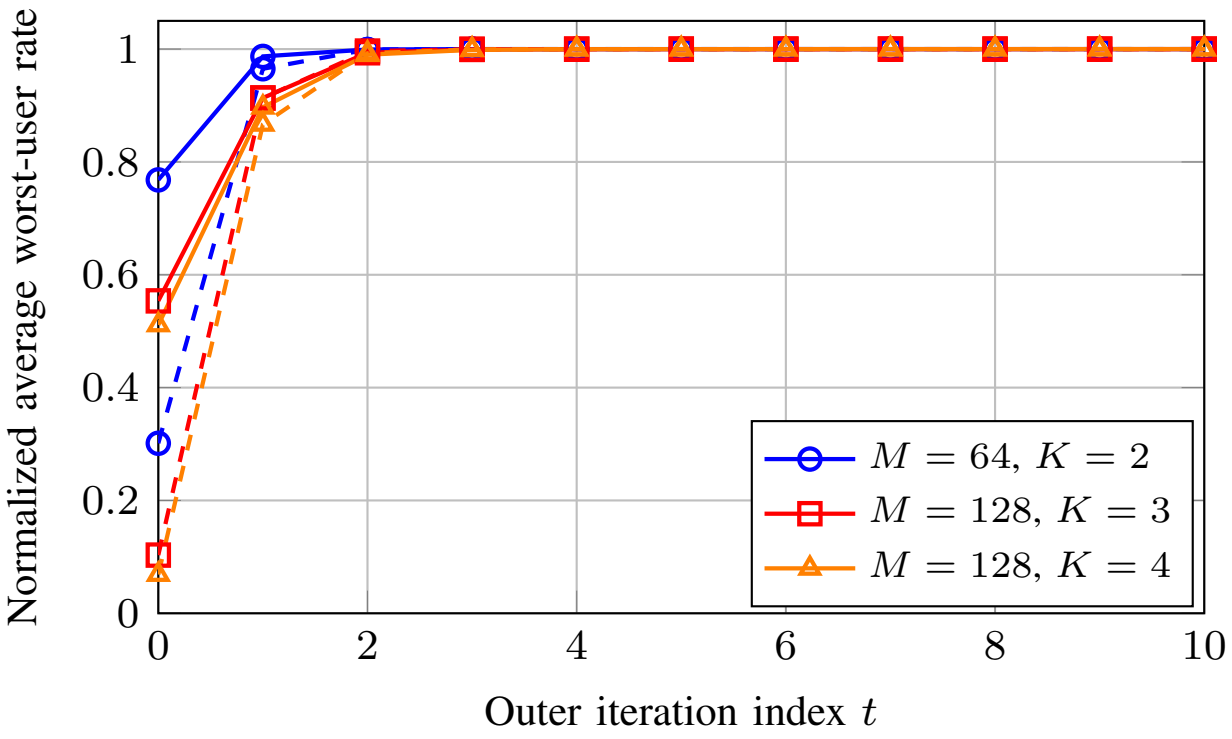
\begin{figure}[t]
    \centering
    \begin{tikzpicture}
    \begin{axis}[
        width=8.5cm,
        height=5.5cm,
        xmin=0, xmax=10,
        xtick={0,2,4,6,8,10},
        ymin=0, ymax=1.05,
        ytick={0,0.2,0.4,0.6,0.8,1.0},
        grid=major,
        xlabel={Outer iteration index $t$},
        ylabel={Normalized average worst-user rate},
        unbounded coords=jump,
        ticklabel style={font=\footnotesize},
        x label style={font=\footnotesize},
        y label style={font=\footnotesize},
        legend style={
            at={(0.99,0.01)},
            anchor=south east,
            font=\scriptsize,
            inner sep=2pt,
            fill=white,
            draw=black,
            legend columns=1
        },
        legend cell align=left,
    ]

    \addplot[
        blue, thick, mark=o,
        mark options={solid, fill=white}
    ]
    table[x=iteration, y=rate_M64_K2, col sep=space]
    {figures/conv_out.dat};
    \addlegendentry{$M=64$, $K=2$}

    \addplot[
        blue, thick, dashed, mark=o,
        mark options={solid, fill=white}, forget plot
    ]
    table[x=iteration, y=rate_M64_K2_random, col sep=space]
    {figures/conv_out.dat};

    \addplot[
        red, thick, mark=square,
        mark options={solid, fill=white}
    ]
    table[x=iteration, y=rate_M128_K3, col sep=space]
    {figures/conv_out.dat};
    \addlegendentry{$M=128$, $K=3$}

    \addplot[
        red, thick, dashed, mark=square,
        mark options={solid, fill=white}, forget plot
    ]
    table[x=iteration, y=rate_M128_K3_random, col sep=space]
    {figures/conv_out.dat};

    \addplot[
        orange, thick, mark=triangle,
        mark options={solid, fill=white}
    ]
    table[x=iteration, y=rate_M128_K4, col sep=space]
    {figures/conv_out.dat};
    \addlegendentry{$M=128$, $K=4$}

    \addplot[
        orange, thick, dashed, mark=triangle,
        mark options={solid, fill=white}, forget plot
    ]
    table[x=iteration, y=rate_M128_K4_random, col sep=space]
    {figures/conv_out.dat};

    \end{axis}
\end{tikzpicture}
    \caption{Average convergence behavior of the proposed
\ac{SCA}--\ac{KKT} method over $100$ independent
realizations for $(M,K)\in\{(64,2),(128,3),(128,4)\}$,
$P_{\textrm{BS}}=20$~dBW, $L=8$, $\bar L=4$,
and $N=100$. Solid and dashed curves correspond to
\ac{LoS}-based \ac{MRT} and best-of-$5000$ random
initializations, respectively.}
    \label{fig:normalized_convergence}
    \vspace{-2mm}
\end{figure}

Fig.~\ref{fig:normalized_convergence} illustrates the convergence behavior of the proposed \ac{SCA}--\ac{KKT} method in terms of the normalized average worst-user rate for different system parameters. With the adopted \ac{LoS}-based \ac{MRT} initialization, the proposed method converges rapidly across all three setups within two to three outer iterations. Moreover, increasing the array size or the number of users does not noticeably affect its convergence behavior. To assess the impact of initialization, we also consider a random initialization in which $5000$ random beam-focusing matrices satisfying the transmit power constraint are generated, and the one yielding the highest initial worst-user sample-average \ac{SINR} is selected. For each realization, the worst-user rates achieved with both strategies are normalized by the final value obtained with the \ac{LoS}-based \ac{MRT} initialization. Although the latter provides a considerably better starting point, both initialization strategies yield identical final average worst-user rates. These results confirm the suitability of \ac{LoS}-based \ac{MRT} initialization and indicate that the final performance is largely insensitive to the initialization choice.

Table~\ref{tab:sample_runtime_comparison} summarizes the effect of the number of \ac{SAA} samples $N$ on the performance and runtime for a setup with $K=2$ users. The proposed \ac{SCA}--\ac{KKT} method achieves the same average worst-user rate as the CVX-based implementation for all considered values of $N$, which validates the iterative \ac{KKT}-based procedure in Section~\ref{sec:inner_iter}. The runtime results further demonstrate the computational advantage of the proposed method, whose average runtime increases only marginally with $N$, while the CVX-based implementation becomes substantially more computationally demanding. This advantage follows from the iterative \ac{KKT}-based procedure (including efficient bisection updates avoiding repeated matrix inversions), which bypasses the computational burden associated with a general-purpose convex solver. In addition, the results indicate that a moderate number of \ac{SAA} samples (i.e., $50$--$100)$ is sufficient to achieve near-optimal performance while keeping the computational complexity low in the considered setup.

\begin{table}[t]
\centering
\small
\setlength{\tabcolsep}{2.8pt}
\renewcommand{\arraystretch}{1.15}
\begin{tabular}{c|cc|ccc}
\hline
&
\multicolumn{2}{c|}{\shortstack{\textbf{Average worst-user rate}\\\textbf{[bits/s/Hz]}}}
&
\multicolumn{3}{c}{\shortstack{\textbf{Runtime}\\\textbf{[s]}}}
\\
\cline{2-6}
$N$
&
Proposed
&
CVX
&
Proposed
&
CVX
&
Speedup
\\
\hline
\hline
10   & 4.757 & 4.758 & 0.450 & 9.74    & $21.6\times$  \\
20   & 4.830 & 4.827 & 0.422 & 13.16   & $31.1\times$  \\
50   & 4.874 & 4.874 & 0.409 & 24.08   & $58.8\times$  \\
100  & 4.884 & 4.884 & 0.443 & 46.52   & $104.9\times$ \\
200  & 4.900 & 4.900 & 0.510 & 103.08  & $202.2\times$ \\
500  & 4.914 & 4.914 & 0.766 & 377.42  & $492.5\times$ \\
1000 & 4.918 & 4.918 & 1.197 & 1075.57 & $898.2\times$ \\
\hline
\end{tabular}
\caption{Average worst-user rate and runtime versus the number of
\ac{SAA} samples $N$, with $M=128$, $K=2$,
$P_{\textrm{BS}}=20$~dBW, $L=8$, $\bar L=4$.}
\label{tab:sample_runtime_comparison}
\vspace{-2mm}
\end{table}

\subsection{Results}

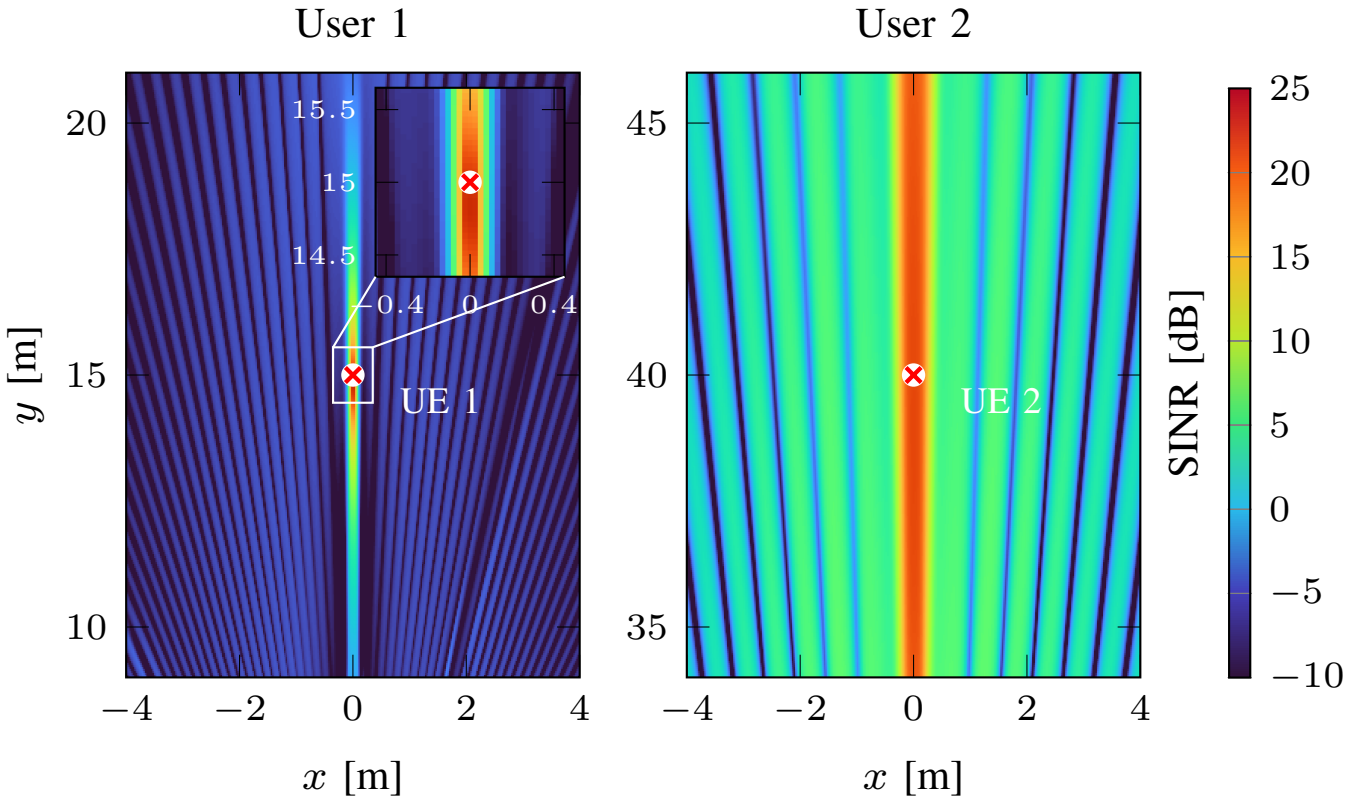
\begin{figure}[t]
    \centering
    \begin{tikzpicture}

    \pgfplotsset{
      colormap={matlabturbo}{
        rgb255=(48,18,59)
        rgb255=(67,62,186)
        rgb255=(40,187,235)
        rgb255=(56,231,123)
        rgb255=(187,231,44)
        rgb255=(250,184,39)
        rgb255=(245,91,18)
        rgb255=(180,4,38)
      }
    }

\hspace{-1mm}

    \begin{axis}[
        name=ax1,
        width=3cm,
        height=4cm,
        scale only axis,
        xmin=-4, xmax=4,
        ymin=9, ymax=21,
        xlabel={$x$ [m]},
        ylabel={$y$ [m]},
        title={User 1},
        axis on top,
        enlargelimits=false,
        tick style={black},
        title style={font=\footnotesize, yshift=-1mm},
        label style={font=\footnotesize},
        ylabel style={yshift=-1mm},
        tick label style={font=\scriptsize}
    ]

        \addplot graphics[
            xmin=-4, xmax=4,
            ymin=9, ymax=21
        ] {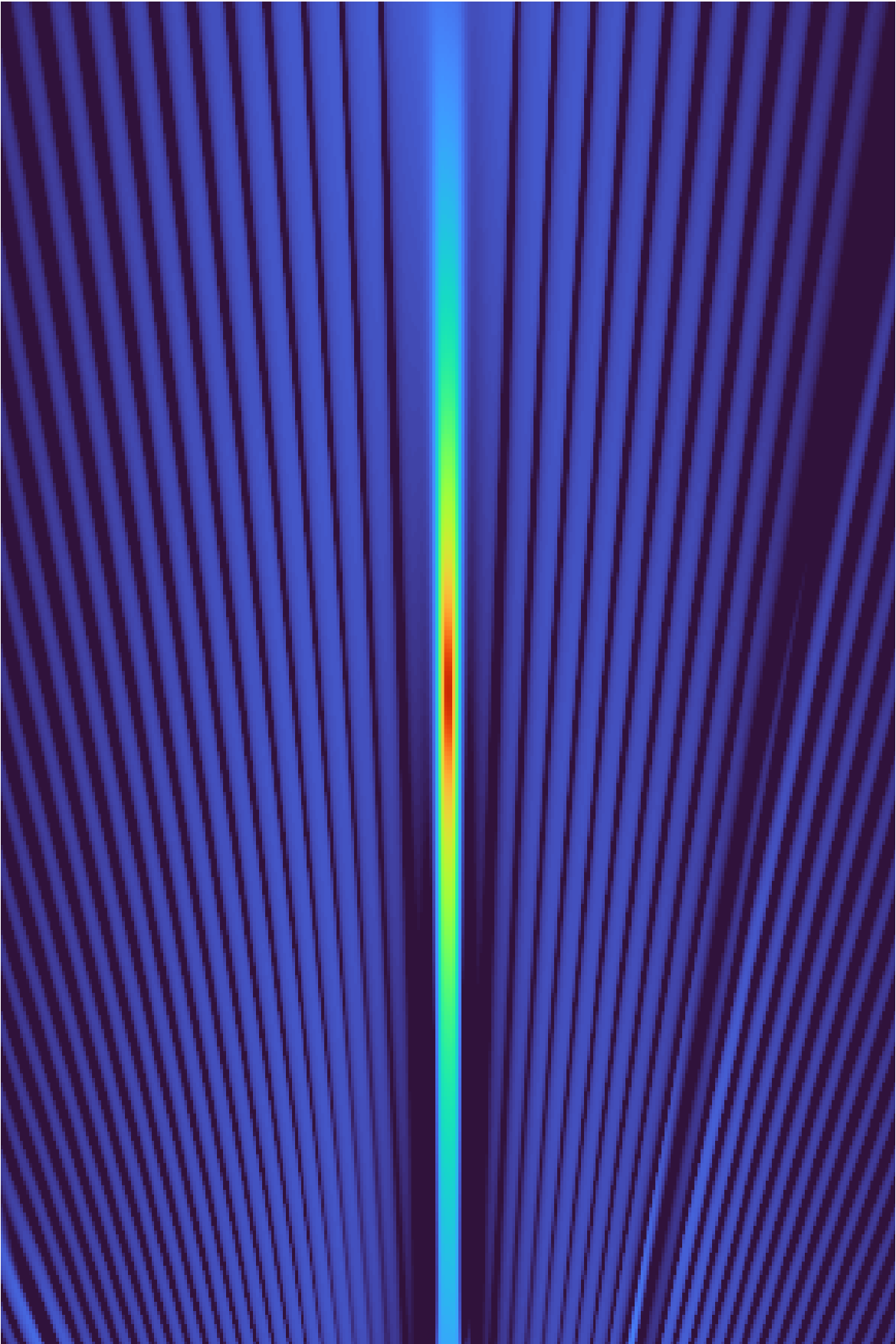};

        \addplot[
            only marks,
            mark=*,
            white,
            mark size=2pt
        ] coordinates {(0,15)};

        \addplot[
            only marks,
            mark=x,
            red,
            thick
        ] coordinates {(0,15)};

        \node[white, font=\scriptsize, anchor=west]
        at (axis cs:0.50,14.5) {UE 1};

        \coordinate (zoomSW) at (axis cs:-0.35,14.45);
        \coordinate (zoomNE) at (axis cs: 0.35,15.55);
        \coordinate (zoomNW) at (axis cs:-0.35,15.55);
        \draw[white, thin] (zoomSW) rectangle (zoomNE);

    \end{axis}

    \begin{axis}[
        name=ax2,
        at={($(ax1.outer north east)+(0cm,0cm)$)},
        anchor=outer north west,
        width=3cm,
        height=4cm,
        scale only axis,
        xmin=-4, xmax=4,
        ymin=34, ymax=46,
        xlabel={$x$ [m]},
        title={User 2},
        axis on top,
        enlargelimits=false,
        tick style={black},
        title style={font=\footnotesize, yshift=-1mm},
        label style={font=\footnotesize},
        tick label style={font=\scriptsize}
    ]

        \addplot graphics[
            xmin=-4, xmax=4,
            ymin=34, ymax=46
        ] {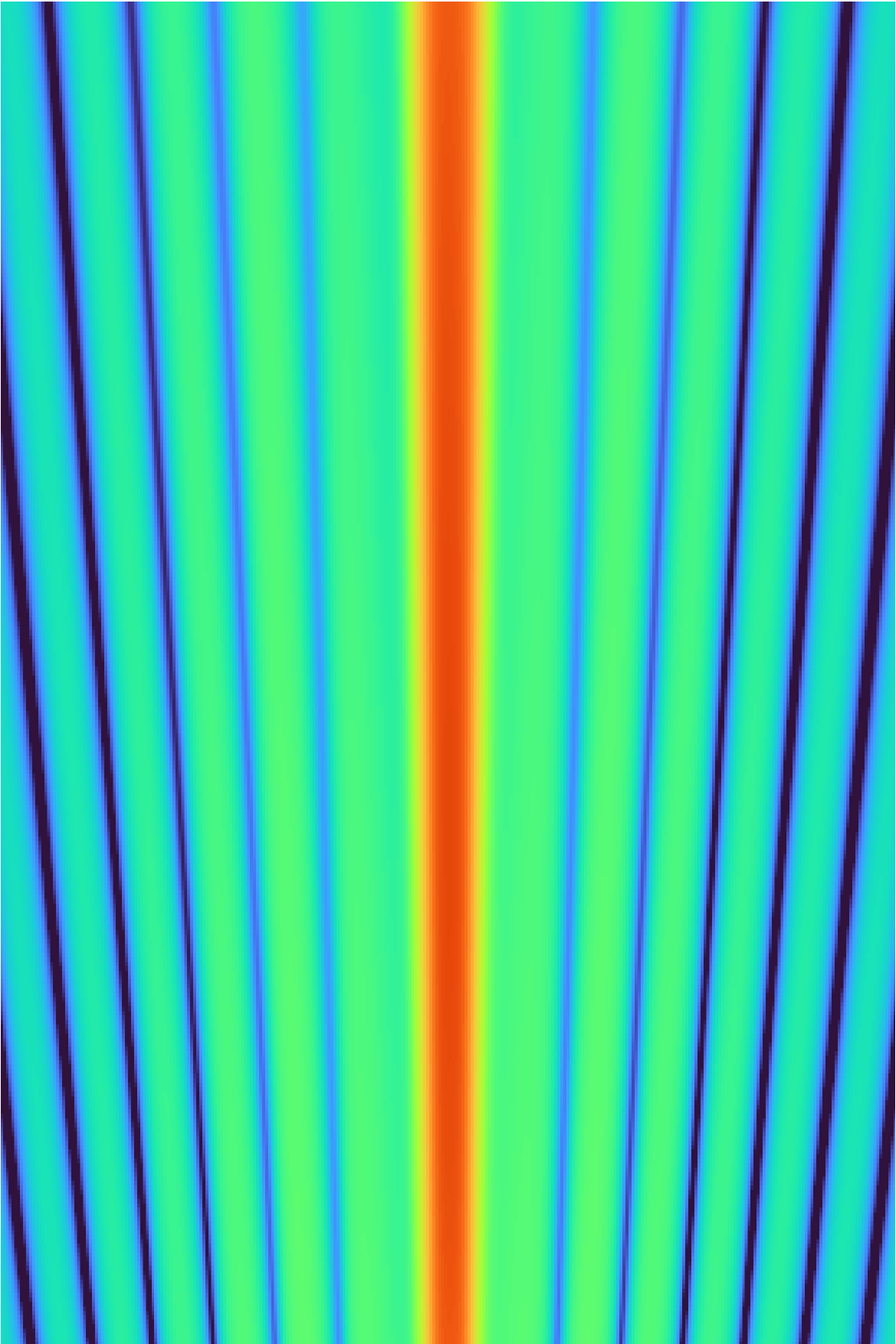};

        \addplot[
            only marks,
            mark=*,
            white,
            mark size=2pt
        ] coordinates {(0,40)};

        \addplot[
            only marks,
            mark=x,
            red,
            thick
        ] coordinates {(0,40)};

        \node[white, font=\scriptsize, anchor=west]
        at (axis cs:0.50,39.5) {UE 2};

    \end{axis}

    \begin{axis}[
        name=ax1inset,
        at={($(ax1.north east)+(-0.1cm,-0.1cm)$)},
        anchor=north east,
        width=1.25cm,
        height=1.25cm,
        scale only axis,
        xmin=-0.45, xmax=0.45,
        ymin=14.35, ymax=15.65,
        axis on top,
        enlargelimits=false,
        tick style={black},
        xtick={-0.4,0,0.4},
        ytick={14.5,15,15.5},
        tick label style={font=\tiny, text = white},
        label style={font=\tiny, text = white},
        colormap name=matlabturbo,
        clip=true
    ]

        \addplot graphics[
            xmin=-4, xmax=4,
            ymin=9, ymax=21
        ] {Results/sinr_kkt_user1.pdf};

        \addplot[
            only marks,
            mark=*,
            white,
            mark size=2pt
        ] coordinates {(0,15)};

        \addplot[
            only marks,
            mark=x,
            red,
            thick
        ] coordinates {(0,15)};

    \end{axis}

    \draw[white, thin] (zoomNW) -- (ax1inset.south west);
    \draw[white, thin] (zoomNE) -- (ax1inset.south east);

    \begin{axis}[
        hide axis,
        scale only axis,
        height=4cm,
        width=0pt,
        at={($(ax2.outer north east)+(0.1cm,-0.65cm)$)},
        anchor=north west,
        colormap name=matlabturbo,
        point meta min=-10,
        point meta max=25,
        colorbar,
        colorbar style={
            height=0.44\columnwidth,
            width=0.14cm,
            ytick={-10,-5,0,5,10,15,20,25},
            ylabel={\ac{SINR} [dB]},
            yticklabel style={font=\scriptsize},
            ylabel style={font=\footnotesize, yshift=40pt},
        }
    ]
        \addplot [draw=none] coordinates {(0,0) (1,1)};
    \end{axis}

\end{tikzpicture}
    \caption{Spatial \ac{SINR} maps of the proposed \ac{SCA}-\ac{KKT} method
    for two users aligned in the angular domain, with
    $\hat{\mathbf p}_1=[0,15]^{\tran}$~m,
    $\hat{\mathbf p}_2=[0,40]^{\tran}$~m,
    $P_{\textrm{BS}}=30$~dBW.}
    \label{fig:kkt_sinr_heatmaps}
\end{figure}

Fig.~\ref{fig:kkt_sinr_heatmaps} illustrates the spatial \ac{SINR} distribution achieved by the proposed \ac{SCA}--\ac{KKT} method under a purely \ac{LoS} channel. Here, we consider $K=2$ users aligned in the angular domain, with $\hat{\mathbf p}_1=[0,15]^{\tran}$~m, $\hat{\mathbf p}_2=[0,40]^{\tran}$~m, and $P_{\textrm{BS}}=30$~dBW. The proposed method forms distinct high-\ac{SINR} regions around the two estimated user locations despite their angular alignment, demonstrating its ability to exploit distance-dependent channel variations to simultaneously serve both users while mitigating inter-user interference.

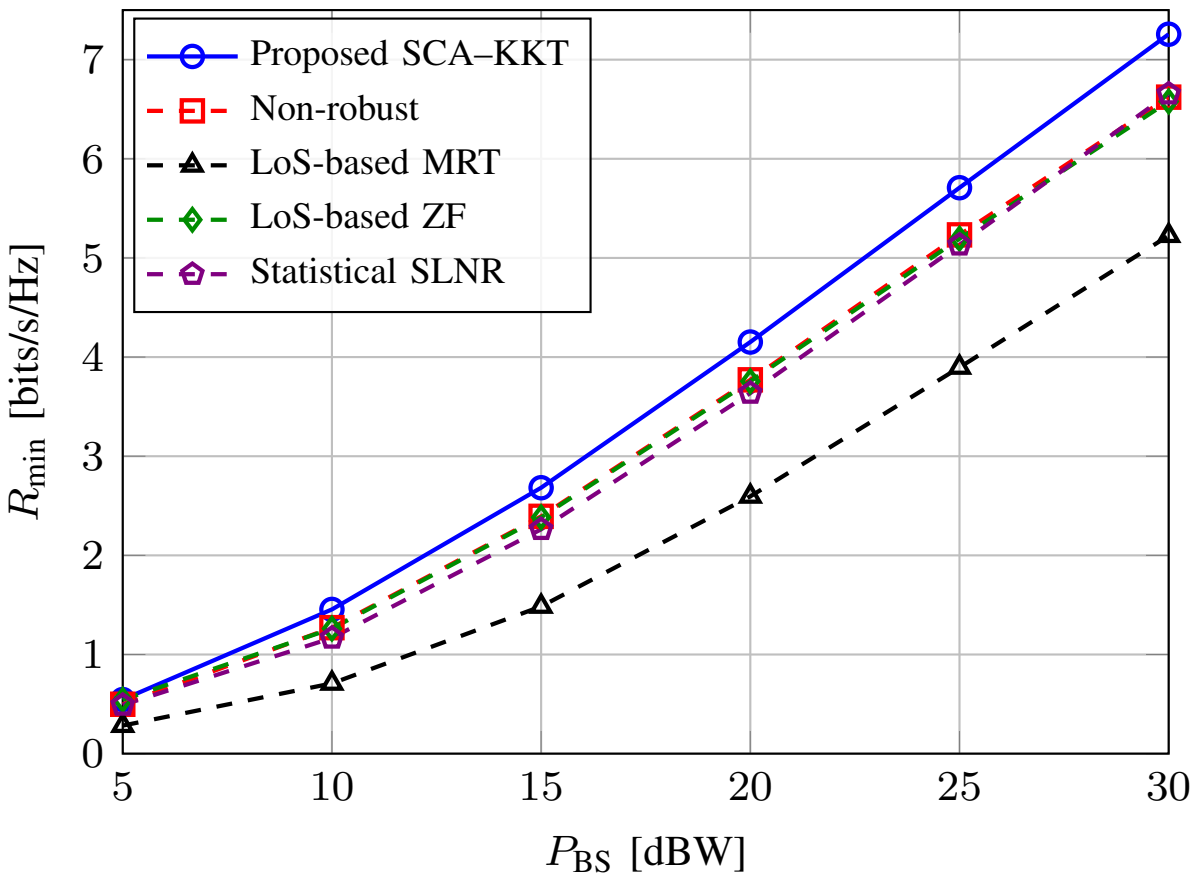
\begin{figure}[t]
    \centering
    \begin{tikzpicture}
    \begin{axis}[
        width=8.5cm,
        height=6.5cm,
        xmin=5, xmax=30,
        xtick={5,10,15,20,25,30},
        ymin=0, ymax=7.5,
        ytick={0,1,2,3,4,5,6,7},
        grid=major,
        xlabel={$P_{\textrm{BS}}$ [dBW]},
        ylabel={$R_{\textrm{min}}$ [bits/s/Hz]},
        legend style={
            at={(0.01,0.99)},
            anchor=north west,
            font=\scriptsize,
            inner sep=2pt,
            fill opacity=0.85,
            draw opacity=1,
            text opacity=1
        },
        legend cell align=left,
        ticklabel style={font=\footnotesize},
        x label style={font=\footnotesize},
        y label style={font=\footnotesize},
    ]

    \addplot[
        blue,
        thick,
        mark=o,
        mark options={solid, fill=white}
    ]
    table[x=P_BS_dBW, y=rate_KKT, col sep=space]
    {figures/powersweep.dat};
    \addlegendentry{Proposed SCA--KKT}

    \addplot[
        red,
        thick,
        dashed,
        mark=square,
        mark options={solid, fill=white}
    ]
    table[x=P_BS_dBW, y=rate_nonrobust, col sep=space]
    {figures/powersweep.dat};
    \addlegendentry{Non-robust}

    \addplot[
        black,
        thick,
        dashed,
        mark=triangle,
        mark options={solid, fill=white}
    ]
    table[x=P_BS_dBW, y=rate_MRT, col sep=space]
    {figures/powersweep.dat};
    \addlegendentry{\ac{LoS}-based \ac{MRT}}

    \addplot[
        green!55!black,
        thick,
        dashed,
        mark=diamond,
        mark options={solid, fill=white}
    ]
    table[x=P_BS_dBW, y=rate_ZF, col sep=space]
    {figures/powersweep.dat};
    \addlegendentry{\ac{LoS}-based \ac{ZF}}

    \addplot[
        violet,
        thick,
        dashed,
        mark=pentagon,
        mark options={solid, fill=white}
    ]
    table[x=P_BS_dBW, y=rate_SLNR, col sep=space]
    {figures/powersweep.dat};
    \addlegendentry{Statistical SLNR}

    \end{axis}
\end{tikzpicture}
    \caption{Average worst-user rate versus transmit power budget, with $M=128$, $K=3$, $L=8$, $\bar L=4$, and $N=100$.}
    \label{fig:power_sweep_worst_user_rate}
    \vspace{-2mm}
\end{figure}

Fig.~\ref{fig:power_sweep_worst_user_rate} plots the average worst-user rate versus the transmit power budget $P_{\textrm{BS}}$. As expected, increasing $P_{\textrm{BS}}$ improves the performance for all considered methods. At low transmit power, the performance gap between the different schemes is relatively small because the system is mainly limited by \ac{AWGN}. The proposed \ac{SCA}--\ac{KKT} method consistently achieves the highest average worst-user rate, with its gains becoming more pronounced as the transmit power increases, since it directly optimizes the worst-user \ac{SINR} while accounting for the joint impact of localization errors and small-scale fading on the desired signal and inter-user interference. The non-robust, \ac{LoS}-based \ac{ZF}, and statistical \ac{SLNR} baselines achieve comparable performance, while \ac{LoS}-based \ac{MRT} yields the lowest rates: since the latter is consistently outperformed by its \ac{ZF} counterpart, we omit it from the remaining comparisons.

\begin{figure}[t]
    \centering
    \begin{tikzpicture}
    \begin{axis}[
        width=8.5cm,
        height=6.5cm,
        xmin=0, xmax=1.5,
        xtick={0,0.25,0.5,0.75,1,1.25,1.5},
        ymin=4.2, ymax=5.8,
        ytick={4.2,4.5,...,5.8},
        grid=major,
        xlabel={$\xi_{\textrm{r,ref}}$ [m]},
        ylabel={$R_{\textrm{min}}$ [bits/s/Hz]},
        unbounded coords=jump,
        ticklabel style={font=\footnotesize},
        x label style={font=\footnotesize},
        y label style={font=\footnotesize},
        legend columns=2,
        legend style={
            at={(0.5,1.01)},
            anchor=south,
            font=\scriptsize,
            inner sep=3pt,
            column sep=8pt,
            fill=white,
            draw=black
        },
        legend cell align=left,
    ]

    \addplot[
        blue, thick, mark=o,
        mark options={solid, fill=white}
    ]
    table[x=xi_major_m, y=rate_KKT, col sep=space]
    {figures/errorsweep.dat};
    \addlegendentry{Proposed SCA--KKT}

    \addplot[
        blue, thick, mark=o,
        mark options={solid, fill=white}, forget plot
    ]
    table[x=xi_major_m, y=rate_KKT_M256, col sep=space]
    {figures/errorsweep.dat};

    \addplot[
        red, thick, dashed, mark=square,
        mark options={solid, fill=white}
    ]
    table[x=xi_major_m, y=rate_nonrobust, col sep=space]
    {figures/errorsweep.dat};
    \addlegendentry{Non-robust}

    \addplot[
        red, thick, dashed, mark=square,
        mark options={solid, fill=white}, forget plot
    ]
    table[x=xi_major_m, y=rate_nonrobust_M256, col sep=space]
    {figures/errorsweep.dat};

    \addplot[
        green!55!black, thick, dashed, mark=diamond,
        mark options={solid, fill=white}
    ]
    table[x=xi_major_m, y=rate_ZF, col sep=space]
    {figures/errorsweep.dat};
    \addlegendentry{\ac{LoS}-based \ac{ZF}}

    \addplot[
        green!55!black, thick, dashed, mark=diamond,
        mark options={solid, fill=white}, forget plot
    ]
    table[x=xi_major_m, y=rate_ZF_M256, col sep=space]
    {figures/errorsweep.dat};

    \addplot[
        violet, thick, dashed, mark=pentagon,
        mark options={solid, fill=white}
    ]
    table[x=xi_major_m, y=rate_SLNR, col sep=space]
    {figures/errorsweep.dat};
    \addlegendentry{Statistical SLNR}

    \addplot[
        violet, thick, dashed, mark=pentagon,
        mark options={solid, fill=white}, forget plot
    ]
    table[x=xi_major_m, y=rate_SLNR_M256, col sep=space]
    {figures/errorsweep.dat};


    \draw[black, thin]
        (axis cs:1,5.14)
        ellipse [x radius=0.3cm, y radius=0.72cm];

    \draw[black, thin]
        (axis cs:1,4.45)
        ellipse [x radius=0.3cm, y radius=0.72cm];


    \node[
        anchor=east,
        font=\scriptsize,
    ] at (axis cs:1.15,5.43) {$M=256$};

    \node[
        anchor=east,
        font=\scriptsize,
    ] at (axis cs:1.15,4.75) {$M=128$};

    \end{axis}
\end{tikzpicture}
    \caption{Average worst-user rate versus radial error standard deviation at the reference distance, with $M\in\{128,256\}$, $K=3$, $P_{\textrm{BS}}=20$~dBW,
    $L=8$, $\bar L=4$, and $N=100$.}
    \label{fig:sigma_r_sweep_worst_user_rate}
    \vspace{-2mm}
\end{figure}
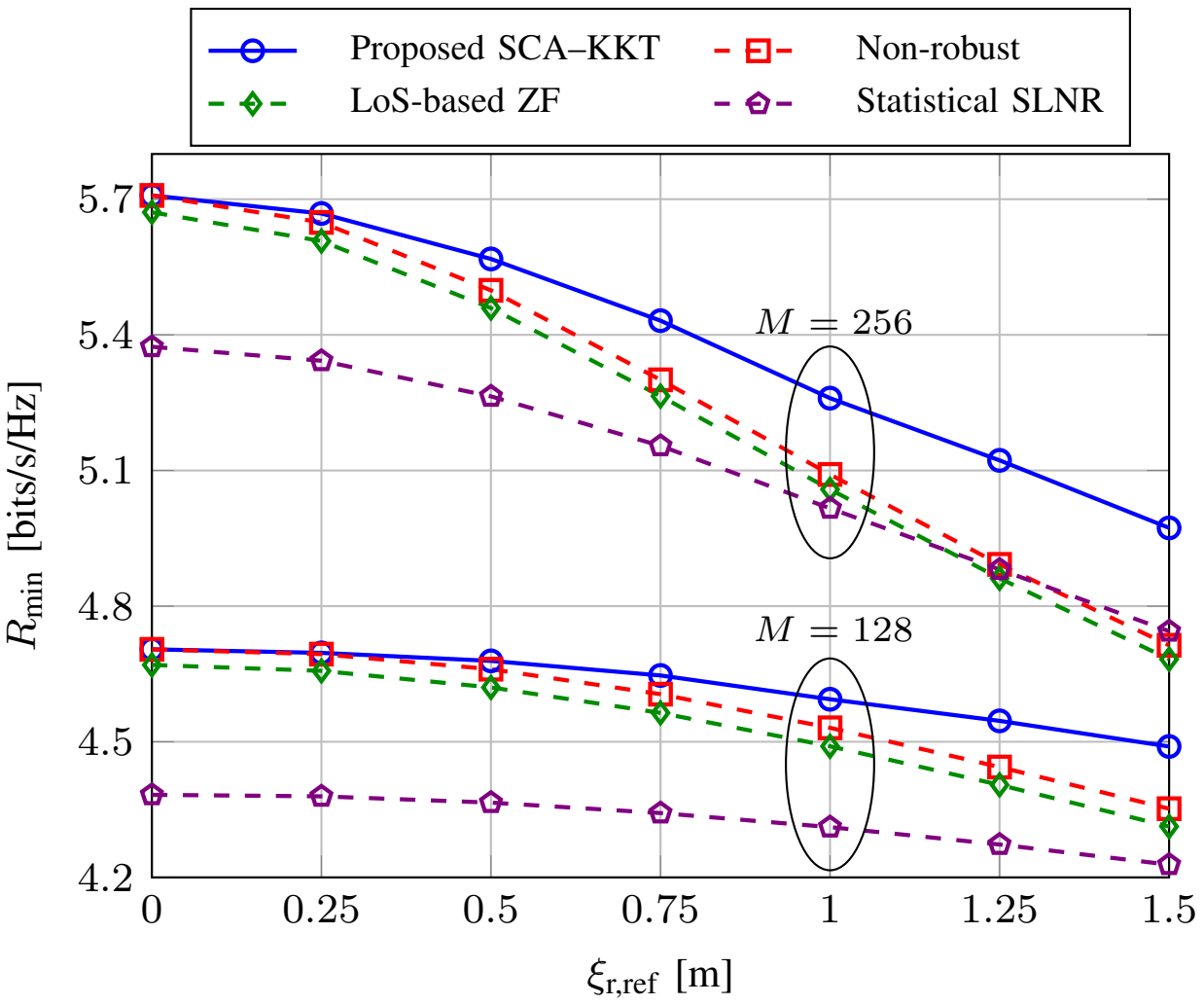

Fig.~\ref{fig:sigma_r_sweep_worst_user_rate} shows the average worst-user rate versus the radial error standard deviation $\xi_{\textrm{r,ref}}$ at the reference distance, with $M\in\{128,256\}$ and user and scatterer locations within the distance range corresponding to $M=128$. As expected, the performance of all considered methods degrades as the user location uncertainty increases due to the greater mismatch between the designed beam-focusing vectors and the actual near-field channels. For both antenna configurations, the proposed \ac{SCA}--\ac{KKT} method achieves the same performance as the non-robust baseline for $\xi_{\textrm{r,ref}}=0$. As $\xi_{\textrm{r,ref}}$ increases, the proposed method experiences a smaller performance degradation compared with the non-robust and \ac{LoS}-based \ac{ZF} baselines, demonstrating its robustness to user location uncertainty. The statistical \ac{SLNR} baseline also exhibits relatively small performance degradation, although it consistently achieves lower rates than the proposed method.

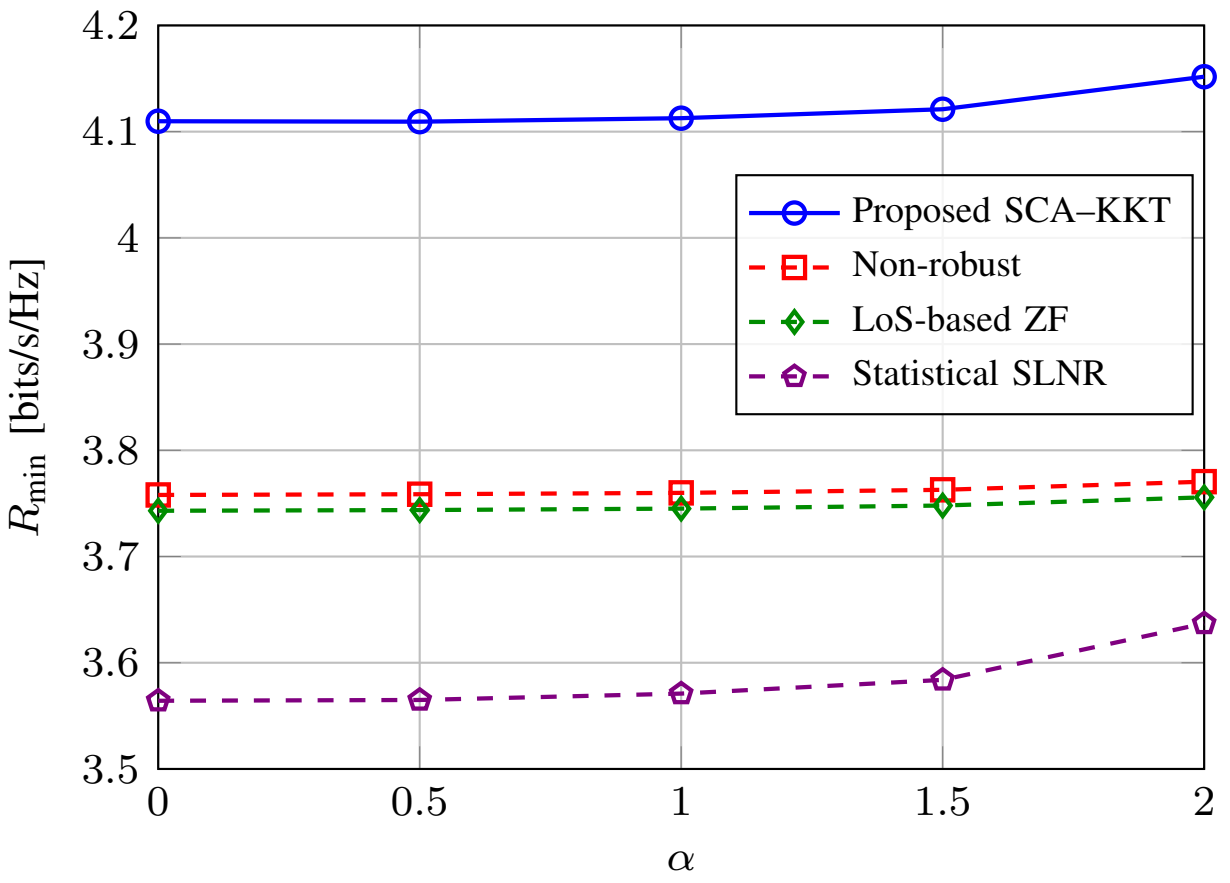
\begin{figure}[t]
    \centering
    \begin{tikzpicture}
    \begin{axis}[
        width=8.5cm,
        height=6.5cm,
        xmin=0, xmax=2,
        xtick={0,0.5,1,1.5,2},
        ymin=3.5, ymax=4.2,
        ytick={3.4,3.5,...,4.2},
        grid=major,
        xlabel={$\alpha$},
        ylabel={$R_{\textrm{min}}$ [bits/s/Hz]},
        legend style={
            at={(0.99,0.8)},
            anchor=north east,
            font=\scriptsize,
            inner sep=2pt,
            fill opacity=0.85,
            draw opacity=1,
            text opacity=1
        },
        legend cell align=left,
        ticklabel style={font=\footnotesize},
        x label style={font=\footnotesize},
        y label style={font=\footnotesize},
    ]

    \addplot[
        blue,
        thick,
        mark=o,
        mark options={solid, fill=white}
    ]
    table[x=alpha, y=KKT, col sep=space]
    {figures/fig_alpha_distance_exponent.dat};
    \addlegendentry{Proposed SCA--KKT}

    \addplot[
        red,
        thick,
        dashed,
        mark=square,
        mark options={solid, fill=white}
    ]
    table[x=alpha, y=NonRobust, col sep=space]
    {figures/fig_alpha_distance_exponent.dat};
    \addlegendentry{Non-robust}

    \addplot[
        green!55!black,
        thick,
        dashed,
        mark=diamond,
        mark options={solid, fill=white}
    ]
    table[x=alpha, y=ZF, col sep=space]
    {figures/fig_alpha_distance_exponent.dat};
    \addlegendentry{\ac{LoS}-based \ac{ZF}}

    \addplot[
        violet,
        thick,
        dashed,
        mark=pentagon,
        mark options={solid, fill=white}
    ]
    table[x=alpha, y=SLNR, col sep=space]
    {figures/fig_alpha_distance_exponent.dat};
    \addlegendentry{Statistical SLNR}

    \end{axis}
\end{tikzpicture}
    \caption{Average worst-user rate versus radial error
    distance-scaling exponent, with $M=128$, $K=3$,
    $P_{\textrm{BS}}=20$~dBW, $L=8$, $\bar L=4$,
    and $N=100$.}
    \label{fig:alpha_distance_exponent}
    \vspace{-2mm}
\end{figure}

Fig.~\ref{fig:alpha_distance_exponent} illustrates the average worst-user rate versus the radial error distance-scaling exponent $\alpha$. According to \eqref{eq:radial_tangential_covariance}, $\alpha=0$ corresponds to a distance-independent radial error standard deviation, whereas $\alpha=2$ corresponds to the quadratic scaling adopted in the other simulations. The proposed \ac{SCA}--\ac{KKT} method consistently achieves the highest average worst-user rate across all considered values of $\alpha$. Moreover, the performance varies only slightly with $\alpha$, indicating that the gains extend across different distance-dependent localization error models.

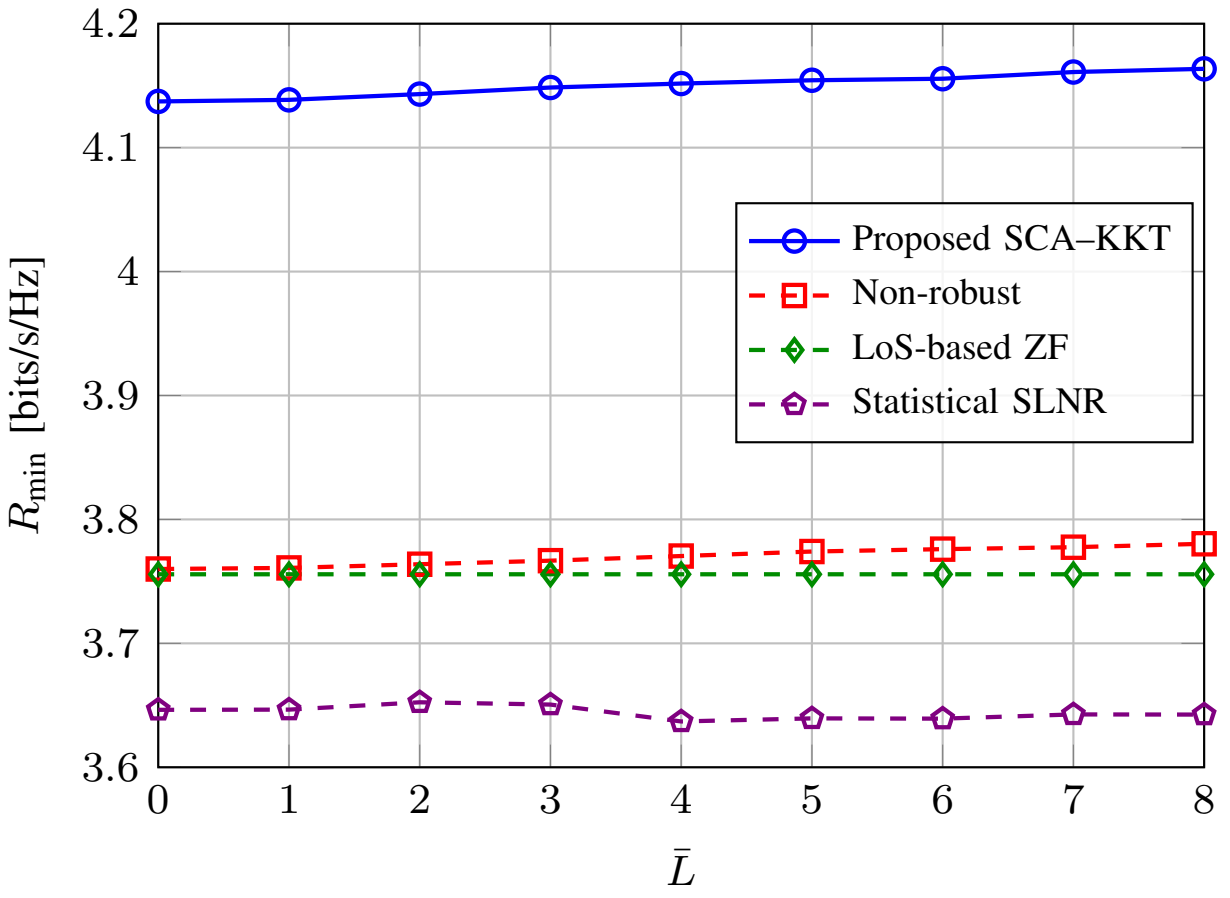
\begin{figure}[t]
    \centering
    \begin{tikzpicture}
    \begin{axis}[
        width=8.5cm,
        height=6.5cm,
        xmin=0, xmax=8,
        xtick={0,1,2,3,4,5,6,7,8,9,10},
        ymin=3.6, ymax=4.2,
        ytick={3.6,3.7,...,4.2},
        grid=major,
        xlabel={$\bar L$},
        ylabel={$R_{\textrm{min}}$ [bits/s/Hz]},
        legend style={
            at={(0.99,0.76)},
            anchor=north east,
            font=\scriptsize,
            inner sep=2pt,
            fill opacity=0.85,
            draw opacity=1,
            text opacity=1
        },
        legend cell align=left,
        ticklabel style={font=\footnotesize},
        x label style={font=\footnotesize},
        y label style={font=\footnotesize},
    ]

    \addplot[
        blue,
        thick,
        mark=o,
        mark options={solid, fill=white}
    ]
    table[x=L_bar, y=rate_KKT, col sep=space]
    {figures/scatterer_effect.dat};
    \addlegendentry{Proposed SCA--KKT}

    \addplot[
        red,
        thick,
        dashed,
        mark=square,
        mark options={solid, fill=white}
    ]
    table[x=L_bar, y=rate_NR, col sep=space]
    {figures/scatterer_effect.dat};
    \addlegendentry{Non-robust}


    \addplot[
        green!55!black,
        thick,
        dashed,
        mark=diamond,
        mark options={solid, fill=white}
    ]
    table[x=L_bar, y=rate_ZF, col sep=space]
    {figures/scatterer_effect.dat};
    \addlegendentry{\ac{LoS}-based \ac{ZF}}

    \addplot[
        violet,
        thick,
        dashed,
        mark=pentagon,
        mark options={solid, fill=white}
    ]
    table[x=L_bar, y=rate_SLNR, col sep=space]
    {figures/scatterer_effect.dat};
    \addlegendentry{Statistical SLNR}

    \end{axis}
\end{tikzpicture}
    \caption{Average worst-user rate versus number of known scatterers, with $M=128$, $K=3$, $P_{\textrm{BS}}=20$~dBW,
    $L=8$, and $N=100$.}
   \label{fig:scatterer_effect}
    \vspace{-2mm}
\end{figure}

Fig.~\ref{fig:scatterer_effect} plots the average worst-user rate versus the number of known scatterers $\bar L$. The true channels include contributions from all $L=8$ scatterers, whereas the channel samples used for beam-focusing design account for only the $\bar L$ known ones. Hence, $\bar L=0$ corresponds to a purely \ac{LoS} channel model for beam-focusing design, while $\bar L=L$ corresponds to complete knowledge of the scatterer locations. For each realization, the scatterer locations are kept fixed, and only the number of scatterers whose locations are known at the \ac{BS} is varied. The proposed \ac{SCA}--\ac{KKT} method consistently achieves the highest average worst-user rate across all values of $\bar L$ and is only mildly affected by incomplete scatterer knowledge, with the performance improving slightly as $\bar L$ increases. The non-robust and statistical \ac{SLNR} baselines also exhibit nearly constant performance, while the \ac{LoS}-based \ac{ZF} baseline remains unaffected since it relies solely on the \ac{LoS} components. Overall, these results indicate that incomplete scatterer knowledge has a limited impact under \ac{LoS}-dominated propagation.

\begin{figure}[t]
    \centering
    \begin{tikzpicture}
    \begin{axis}[
        width=8.5cm,
        height=6.5cm,
        xmin=2, xmax=6,
        xtick={2,3,4,5,6},
        ymin=2.3, ymax=5,
        ytick={2.3,2.8,...,5},
        grid=major,
        xlabel={$K$},
        ylabel={$R_{\textrm{min}}$ [bits/s/Hz]},
        legend style={
            at={(0.99,0.99)},
            anchor=north east,
            font=\scriptsize,
            inner sep=2pt,
            fill opacity=0.85,
            draw opacity=1,
            text opacity=1
        },
        legend cell align=left,
        ticklabel style={font=\footnotesize},
        x label style={font=\footnotesize},
        y label style={font=\footnotesize},
    ]

    \addplot[
        blue, thick, mark=o,
        mark options={solid, fill=white}
    ]
    table[x=K, y=rate_KKT, col sep=space]
    {figures/usersweep.dat};
    \addlegendentry{Proposed SCA--KKT}

    \addplot[
        red, thick, dashed, mark=square,
        mark options={solid, fill=white}
    ]
    table[x=K, y=rate_NR, col sep=space]
    {figures/usersweep.dat};
    \addlegendentry{Non-robust}


    \addplot[
        green!55!black, thick, dashed, mark=diamond,
        mark options={solid, fill=white}
    ]
    table[x=K, y=rate_ZF, col sep=space]
    {figures/usersweep.dat};
    \addlegendentry{\ac{LoS}-based \ac{ZF}}

    \addplot[
        violet, thick, dashed, mark=pentagon,
        mark options={solid, fill=white}
    ]
    table[x=K, y=rate_SLNR, col sep=space]
    {figures/usersweep.dat};
    \addlegendentry{Statistical SLNR}

    \end{axis}
\end{tikzpicture}
    \caption{Average worst-user rate versus number of users, with $M=128$, $P_{\textrm{BS}}=20$~dBW,
    $L=8$, $\bar L=4$, and $N=100$.}
    \label{fig:user_sweep}
    \vspace{-2mm}
\end{figure}
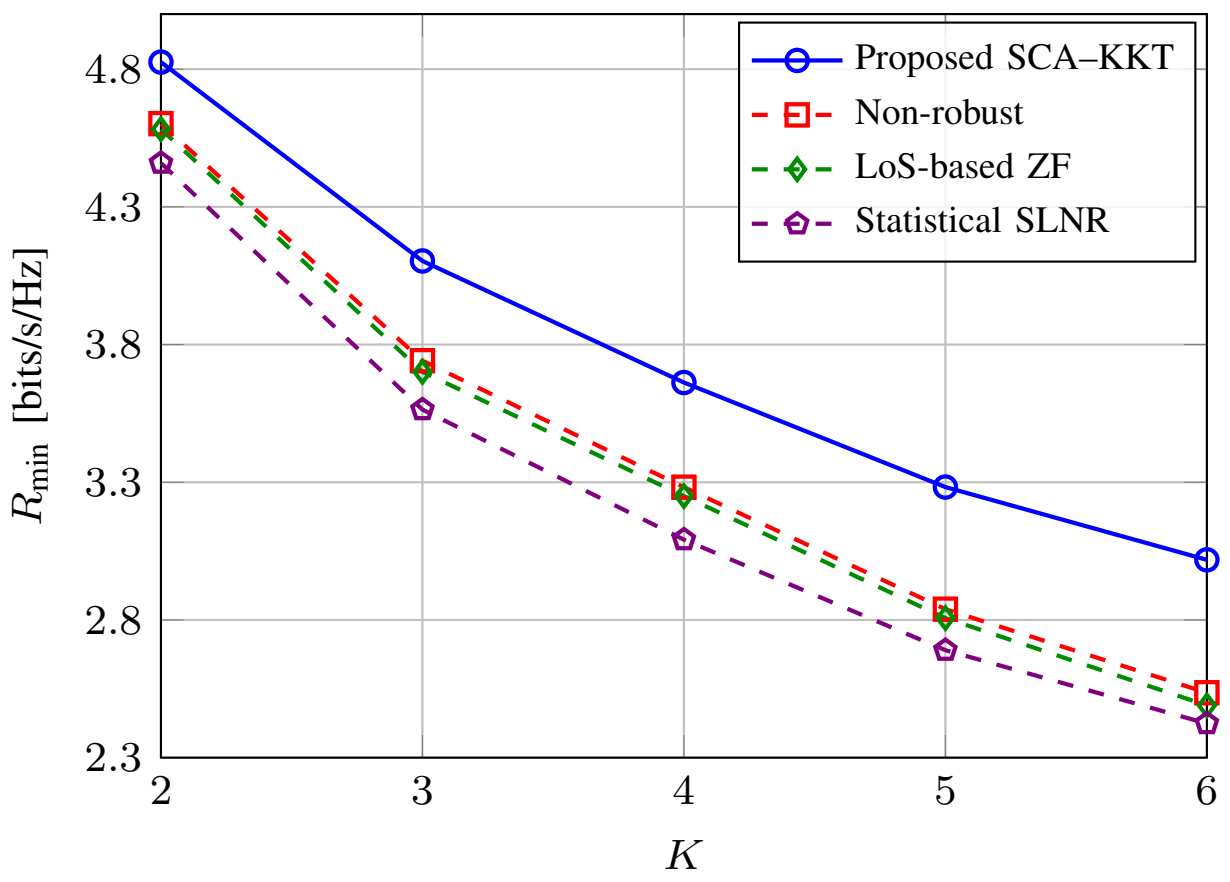

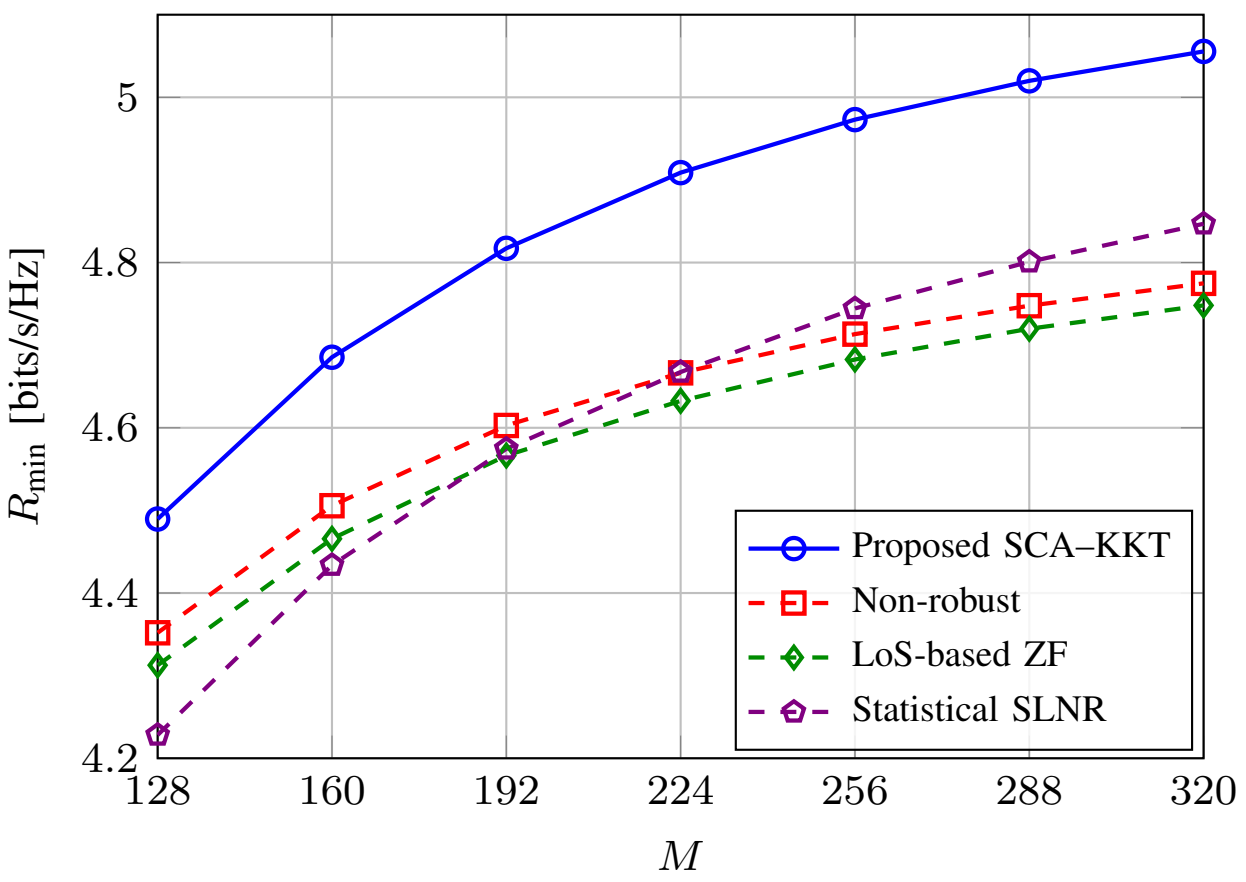
\begin{figure}[t]
    \centering
    \begin{tikzpicture}
\begin{axis}[
    width=8.5cm,
    height=6.5cm,
    xmin=128, xmax=320,
    ymin=4.2, ymax=5.1,
    xtick={128, 160, 192, 224, 256, 288, 320},
    ytick={4.2, 4.4,..., 5.1},
    grid=major,
    xlabel={$M$},
    ylabel={$R_{\textrm{min}}$ [bits/s/Hz]},
    legend style={
        at={(0.99,0.01)},
        anchor=south east,
        font=\scriptsize,
        inner sep=2pt,
        fill opacity=0.85,
        draw opacity=1,
        text opacity=1
    },
    legend cell align=left,
    ticklabel style={font=\footnotesize},
    x label style={font=\footnotesize},
    y label style={font=\footnotesize},
]

\addplot[
    blue, thick, mark=o,
    mark options={solid, fill=white}
]
table[x=M, y=rate_KKT, col sep=space]
{figures/antennasweep.dat};
\addlegendentry{Proposed SCA--KKT}

\addplot[
    red, thick, dashed, mark=square,
    mark options={solid, fill=white}
]
table[x=M, y=rate_NR, col sep=space]
{figures/antennasweep.dat};
\addlegendentry{Non-robust}


\addplot[
    green!55!black, thick, dashed, mark=diamond,
    mark options={solid, fill=white}
]
table[x=M, y=rate_ZF, col sep=space]
{figures/antennasweep.dat};
\addlegendentry{\ac{LoS}-based \ac{ZF}}

\addplot[
    violet, thick, dashed, mark=pentagon,
    mark options={solid, fill=white}
]
table[x=M, y=rate_SLNR, col sep=space]
{figures/antennasweep.dat};
\addlegendentry{Statistical SLNR}

\end{axis}
\end{tikzpicture}
    \caption{Average worst-user rate versus number of
    \ac{BS} antennas, with $K=3$,
    $P_{\textrm{BS}}=20$~dBW, $L=8$, $\bar L=4$,
    and $N=100$.}
    \label{fig:antenna_sweep}
    \vspace{-2mm}
\end{figure}

Fig.~\ref{fig:user_sweep} shows the average worst-user rate versus the number of users $K$. As $K$ increases, the transmit power budget must be shared among more users and inter-user interference becomes more challenging, leading to lower average worst-user rates for all considered methods. Nevertheless, the proposed \ac{SCA}--\ac{KKT} method consistently outperforms the baselines, with performance gap increasing with $K$. Lastly, Fig.~\ref{fig:antenna_sweep} illustrates the average worst-user rate versus the number of \ac{BS} antennas $M$, with user and scatterer locations within the distance range corresponding to $M=128$. As expected, the average worst-user rate increases with $M$ for all considered methods due to the improved beam-focusing resolution of larger arrays, with the proposed method maintaining a substantial performance advantage over the baselines. The performance trends in Figs.~\ref{fig:user_sweep} and \ref{fig:antenna_sweep}, together with the computational complexity analysis and the runtime results in Table~\ref{tab:sample_runtime_comparison}, support the scalability of the proposed method.

\section{Conclusion and Future Work}\label{Conclusion}

We developed a stochastic robust beam-focusing framework for \ac{DL} \ac{XL-MIMO} systems under imperfect localization, aiming to maximize the worst-user average \ac{SINR}. We formulated a \ac{SAA}-based approximation of the original problem, which is addressed by the proposed \ac{SCA}--\ac{KKT} method. Numerical results demonstrated that the proposed method reproduces the CVX-based implementation results while substantially reducing the runtime, particularly as the number of \ac{SAA} samples increases. Moreover, explicitly accounting for user location uncertainty improves the average worst-user rate compared with non-robust beam focusing and conventional baselines, especially under large localization errors, high transmit power budgets, and strong inter-user interference. The proposed method also maintains its performance advantage under incomplete scatterer knowledge and across different numbers of users and \ac{BS} antennas. Future work may incorporate user mobility and time-varying location uncertainty, practical hardware impairments and wideband effects, and hybrid architectures.

\appendix

\subsection{Proof of Proposition~\ref{prop:conv_inner}} \label{app:conv_inner}

For a given $\boldsymbol{\lambda}^{(t,s-1)}\in\mathcal D$, forming the partial Lagrangian of \eqref{eq:qol_joint_sca_subproblem} with respect to the sample-average \ac{SINR} constraints yields the maximization of $\sum_{k=1}^{K}\lambda_k^{(t,s-1)}\widetilde{\eta}_k$ subject to the linearized sampled \ac{SINR} and transmit power constraints. Let $\varphi^{(t)}(\boldsymbol{\lambda})$ denote the optimal value of this maximization for a given $\boldsymbol{\lambda}\in\mathcal D$, which is a convex function of $\boldsymbol{\lambda}$. The sequential updates in \eqref{eq:qol_rho_update_nested}--\eqref{eq:qol_surrogate_eta} satisfy the \ac{KKT} conditions of this convex optimization problem and are therefore equivalent to solving \eqref{eq:qol_joint_sca_subproblem} for the given $\boldsymbol{\lambda}^{(t,s-1)}$. Under the stated uniqueness condition, we have $\nabla\varphi^{(t)}(\boldsymbol{\lambda}^{(t,s-1)}) = \widetilde{\boldsymbol{\eta}}^{(t,s)}$. Since the projection onto $\mathcal D$ is invariant under a common shift of all coordinates, the residual $\widetilde{\gamma}^{(t,s)}\mathbf 1-\widetilde{\boldsymbol{\eta}}^{(t,s)}$ in \eqref{eq:lambda_update} yields the same projected update as $-\nabla\varphi^{(t)}(\boldsymbol{\lambda}^{(t,s-1)})$. Hence, \eqref{eq:qol_lambda_update_nested} corresponds to projected gradient descent on $\varphi^{(t)} (\cdot)$. Its convergence follows under the stated smoothness conditions and suitable selection of the step sizes $\{ \mu_{s} \}$, e.g., using a sufficiently small constant step size or backtracking line search satisfying Armijo's rule along the projection arc \cite[Sec.~2.3.2]{Bertsekas1999_NonlinearProgramming}. Consequently, the recovered primal and dual variables converge to a solution satisfying the \ac{KKT} conditions of \eqref{eq:qol_joint_sca_subproblem}. \hfill \IEEEQED

\subsection{Proof of Proposition~\ref{prop:conv_outer}} \label{app:conv_outer}

The convergence of the outer \ac{SCA} iterations follows from the properties of the first-order approximation in \eqref{eq:qol_lower_bound}. Since $q_{k,n}(\mathbf u_k,\eta_{k,n})$ is jointly convex in $(\mathbf u_k,\eta_{k,n})$ for $\eta_{k,n}>0$, its first-order approximation is a global lower bound, i.e.,
\begin{align}
\widehat q_{k,n}^{(t)}(\mathbf u_k,\eta_{k,n})
\le
q_{k,n}(\mathbf u_k,\eta_{k,n}),
\quad
\forall \mathbf u_k,\ \eta_{k,n}>0.
\label{eq:qol_global_lower_bound_property}
\end{align}
Combining \eqref{eq:qol_global_lower_bound_property} with the nonnegativity of the sampled \acp{SINR} ensures that $\widetilde{\eta}_{k,n}$ remains a valid lower bound on the sampled \ac{SINR} regardless of its sign. We now establish the two convergence properties stated in Proposition~\ref{prop:conv_outer}.

\textit{a)}~At the beginning of the $t$-th outer iteration, the auxiliary variables at the operating point correspond to the sampled \acp{SINR} from the previous iteration according to \eqref{eq:qol_actual_eta_update}, i.e., $\eta_{k,n}^{(t-1)} = \gamma_{k,n}(\U^{(t-1)})$, $\forall k,n$, and the sampled \ac{SINR} constraints in \eqref{eq:saa_problem_eta_u} hold with equality. Since the approximation is tight at this point, $\big(\U^{(t-1)},\{\eta_{k,n}^{(t-1)}\}\big)$ and $\gamma^{(t-1)}$ are also feasible for \eqref{eq:qol_joint_sca_subproblem}. Let $\widetilde{\gamma}^{(t)} = \widetilde{\gamma}^{(t,s_t)}$ denote the objective value obtained upon termination of the inner iterations at the $t$-th outer iteration. Since the previous operating point is feasible for \eqref{eq:qol_joint_sca_subproblem} and this subproblem is solved to optimality, we have
\begin{align}
\widetilde{\gamma}^{(t)}
\ge
\gamma^{(t-1)}.
\label{eq:surrogate_monotonicity}
\end{align}
Moreover, the solution of \eqref{eq:qol_joint_sca_subproblem} at the $t$-th outer iteration satisfies the linearized sampled \ac{SINR} constraints in \eqref{eq:qol_joint_sca_subproblem_sampledSINR}, i.e.,
\begin{align}
\sum_{i\neq k}
(\mathbf u_i^{(t)})^{\herm}
\mathbf H_{k,n}
\mathbf u_i^{(t)}
+
\sigma_k^2
\le
\widehat q_{k,n}^{(t)}
(
\mathbf u_k^{(t)},
\widetilde{\eta}_{k,n}^{(t,s_t)}
).
\label{eq:surrogate_implies_original}
\end{align}
For $\widetilde{\eta}_{k,n}^{(t,s_t)}>0$, combining \eqref{eq:qol_global_lower_bound_property} and \eqref{eq:surrogate_implies_original} shows that the actual sampled \ac{SINR} is no smaller than $\widetilde{\eta}_{k,n}^{(t,s_t)}$. For $\widetilde{\eta}_{k,n}^{(t,s_t)}\leq0$, the same follows from the nonnegativity of the sampled \ac{SINR}. Therefore, we have
\begin{align}
\gamma_{k,n}(\U^{(t)})
\ge
\widetilde{\eta}_{k,n}^{(t,s_t)},
\quad
\forall k,n.
\label{eq:actual_sinr_dominates_surrogate}
\end{align}
Averaging over the samples and taking the minimum over the users gives
\begin{align}
\gamma^{(t)}
\ge
\widetilde{\gamma}^{(t)}.
\label{eq:actual_dominates_surrogate_objective}
\end{align}
Combining \eqref{eq:surrogate_monotonicity} and \eqref{eq:actual_dominates_surrogate_objective} results in
\begin{align}
\gamma^{(t)}
\ge
\widetilde{\gamma}^{(t)}
\ge
\gamma^{(t-1)},
\label{eq:outer_monotonic_chain}
\end{align}
which proves that the sequence $\{\gamma^{(t)}\}$ is nondecreasing. This sequence is also bounded above. By the Cauchy--Schwarz inequality and the transmit power constraint, we have
\begin{align}
|\mathbf h_{k,n}^{\herm}\mathbf u_k|^2
\le
\|\mathbf h_{k,n}\|_2^2
\|\mathbf u_k\|_2^2
\le
P_{\textrm{BS}}
\|\mathbf h_{k,n}\|_2^2.
\label{eq:signal_power_upper_bound}
\end{align}
Neglecting the nonnegative interference term in the denominator of the sampled \ac{SINR} in \eqref{sampled_SINR} gives
\begin{align}
\gamma_{k,n}(\U)
\le
\frac{
P_{\textrm{BS}}
\|\mathbf h_{k,n}\|_2^2
}{
\sigma_k^2
},
\quad
\forall k,n.
\label{eq:sampled_sinr_upper_bound}
\end{align}
Since the sampled channels have finite power, \eqref{eq:sampled_sinr_upper_bound} provides a finite upper bound on each sampled \ac{SINR}, and hence on $\gamma^{(t)}$ in \eqref{eq:qol_actual_gamma_update}. Therefore, the nondecreasing sequence $\{\gamma^{(t)}\}$ converges.

\textit{b)}~The approximation in \eqref{eq:qol_lower_bound} satisfies the standard inner-approximation conditions, namely, the global lower-bound property together with tightness, and gradient consistency at the operating point. Moreover, at any feasible point with $\eta_{k,n}>0$, $\forall k,n$, appropriately decreasing the beam-focusing matrix $\U$, the auxiliary variables $\{\eta_{k,n}\}$, and the worst-user sample-average \ac{SINR} variable $\gamma$ provides a direction that strictly satisfies all active constraints of \eqref{eq:saa_problem_eta_u}, establishing the Mangasarian--Fromovitz constraint qualification. Therefore, by the convergence results for \ac{SCA} in \cite{Marks1978_InnerApproximation}, every accumulation point with strictly positive sampled \acp{SINR} satisfies the \ac{KKT} conditions of \eqref{eq:saa_problem_eta_u}. Furthermore, the positive initialization and the monotonicity established in part~\textit{a)} ensure that the worst-user sample-average \ac{SINR} at every accumulation point is strictly positive. Let $\U^\star$ denote such an accumulation point, and let user $k$ attain the minimum sample-average \ac{SINR}. For any $\epsilon\in(0,1)$, construct $\U_\epsilon$ by scaling $\mathbf u_k^\star$ by $(1-\epsilon)$ while keeping the other beam-focusing vectors unchanged. This preserves the transmit power constraint and yields $\gamma_{k,n}(\U_\epsilon)=(1-\epsilon)^2\gamma_{k,n}(\U^\star)$. Consequently, we have
\begin{align}
\min_{i=1,\ldots,K} \frac{1}{N}\sum_{n=1}^{N}\gamma_{i,n}(\U_\epsilon)
&\le (1-\epsilon)^2\frac{1}{N}\sum_{n=1}^{N}\gamma_{k,n}(\U^\star)\\
&< \min_{i=1,\ldots,K} \frac{1}{N}\sum_{n=1}^{N}\gamma_{i,n}(\U^\star).
\end{align}
Since $\epsilon$ can be arbitrarily small, no such accumulation point is a local minimum of the worst-user sample-average \ac{SINR} subject to the transmit power constraint. \hfill \IEEEQED

\addcontentsline{toc}{chapter}{References}
\bibliographystyle{IEEEtran}
\bibliography{refs_abbr,refs}

\end{document}